\documentclass[aps,prl,reprint,amsmath,amssymb,floatfix,superscriptaddress,nobibnotes]{revtex4-2}
\usepackage[T1]{fontenc}
\usepackage{bm,graphicx}
\usepackage{xcolor}
\usepackage[hidelinks]{hyperref}
\newcommand{\F}{\mathbf F}
\newcommand{\dd}{\,\mathrm d}
\hypersetup{pdfauthor={Lingling Chen and Shengyou Yang},pdftitle={How Can a Finite Elastic Crease Relax at Fixed Contact Length?}}
\begin{document}

\title{How Can a Finite Elastic Crease Relax at Fixed Contact Length?}
\author{Lingling Chen}
\affiliation{Department of Mechanics, School of Mechanics and Engineering Science, Peking University, Beijing 100871, China}
\affiliation{Department of Engineering Mechanics, School of Civil Engineering, Shandong University, Jinan 250061, China}

\author{Shengyou Yang}
\email[Corresponding author: ]{syang_mechanics@sdu.edu.cn}
\affiliation{Department of Engineering Mechanics, School of Civil Engineering, Shandong University, Jinan 250061, China}
\date[]{}
\begin{abstract}
A surface crease in a compressed soft solid brings two parts of its free surface into contact. Its outline fixes the contact length and opening profile but leaves the material stretch at the mouth undetermined. We construct a finite plane-strain crease in mixed coordinates. A scalar generating function preserves area exactly, and matching across a finite annulus makes the deformation gradient continuous from the folded core to the compressed exterior. At fixed contact endpoints, redistributing stretch near the mouth lowers the elastic energy while retaining the $3/2$ opening law. Allowing the contact length to vary gives a fold with lower energy than uniform compression at $35.8\%$, below the $36.24\%$ matched-asymptotic estimate. Scaled copies give a numerical upper bound on the compression for loss of strong local energetic stability.
\end{abstract}\maketitle

A crease forms when compression folds a free surface inward until two distinct surface points touch~\cite{LiReview}. Gent and Cho observed sharp creases on the inner face of bent rubber blocks at about $35\%$ local compression~\cite{Gent}. Even a crease too small to see presents a finite-deformation problem~\cite{CaoHutchinson}. As its depth tends to zero, its displacement vanishes but material near the root still turns through a finite angle~\cite{Unfold}. This distinction explains why the incremental surface instability~\cite{Biot} and its second-variation formulation~\cite{CYW} leave room for an energetically favorable fold at a smaller compression.

The small-depth limit couples the folded core to the compressed exterior. The root retains a scale-independent shape whose stress depends on the constitutive law~\cite{Silling,Coexist}. Hohlfeld and Mahadevan related the energy cost of forming this core to work supplied by the compressed exterior~\cite{Unfold,Patterns}. Connecting the two regions by asymptotic matching then gave Ciarletta a nucleation-load estimate~\cite{Ciarletta}, and the driving force on the incipient singularity provides a related onset criterion~\cite{SoftNuc}. At the scale of the fold, numerical solutions distinguish regions that release energy from regions that store it, even when the total excess vanishes~\cite{Tallinen}.

Consider now a fold of finite depth whose two contact endpoints are known. An energy comparison with the flat state can test this fold at a prescribed load~\cite{Hong}. Its measured opening law~\cite{Cusp}, however, specifies the shape of the free faces and leaves open how much material stretch each face carries. Can a fold lower its energy by redistributing that stretch while its contact length stays fixed? We use mixed coordinates to follow the same material points from the folded root through the mouth to the far field. A generating function lets us change the stretch distribution while preserving area point by point. Allowing the contact length to change then gives a stronger energetic bound for the flat surface.

\begin{figure*}[t]
\centering\includegraphics[width=.99\textwidth]{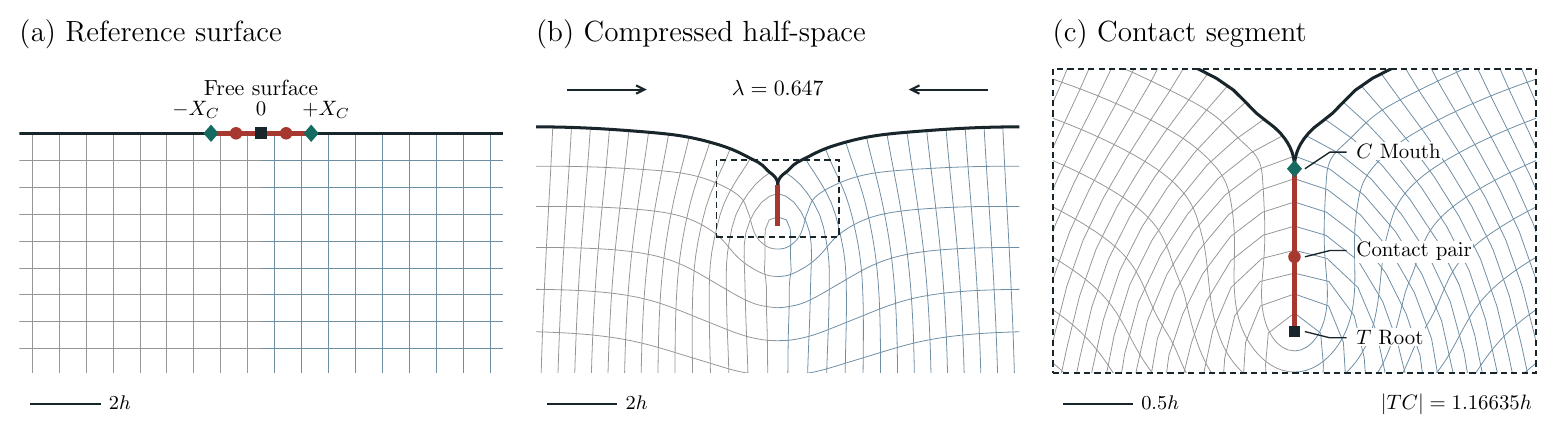}\par\smallskip\includegraphics[width=.99\textwidth]{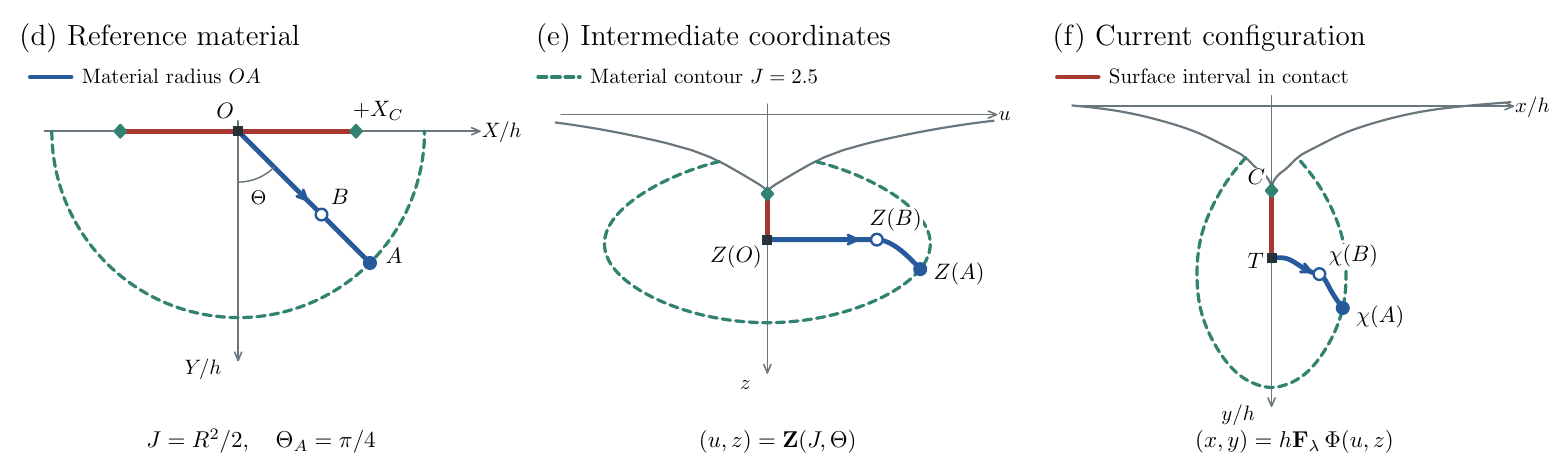}
\caption{Material map at $\lambda_0=0.647$. (a--c) Surface labels on opposite sides meet along the red contact segment $TC$. The square marks the root $T$, the circles an interior contact pair, and the diamonds the mouth $C$. Panel (c) enlarges the dashed window in (b) with additional material lines and equal axis scales. (d--f) The solid blue curve follows the same material radius $OA$ through the reference, intermediate and current configurations. Along it $\Theta=\pi/4$, and $J$ increases from 0 at $O$ to 1 at $B$ (open circle) and 2.5 at $A$ (filled circle). The dashed green curve follows the material semicircle $J=2.5$. The two curves meet at $A$ in (d) and at its images in (e,f). The red contact extends from $T=\bm\chi(O)$ to $C=\bm\chi(\pm X_C,0)$.}\label{fig:geometry}
\end{figure*}

\textit{A mixed-coordinate map for the finite crease.---} Take the reference half-space $Y\ge0$ in plane strain, with frictionless nonadhesive self-contact, a free exterior surface and negligible surface energy. Surface tension and adhesive pinning introduce additional contact-line mechanics~\cite{Cap,Pin}, while electrical loading of a bonded layer can select between localized folds and grooves~\cite{Landis}. Let $h$ set the fold size and write $\bm\xi=(X,Y)/h=(R\sin\Theta,R\cos\Theta)$, $J=R^2/2$, and $\F_\lambda=\mathrm{diag}(\lambda,\lambda^{-1})$. Figure~\ref{fig:geometry}(d--f) tracks a material radius through all three coordinate systems. Its reference origin $O$ maps to the current root $T$. For every material point, Eq.~\eqref{eq:full} gives the current position $\bm\chi=(x,y)$ and displacement $\bm\chi-(X,Y)$. The intermediate pair is $(u,z)=\bm Z(J,\Theta)$.

\begin{equation}
 \bm\chi(X,Y)=h\F_\lambda\,\Phi(u,z)\label{eq:full}
\end{equation}
\begin{equation}
 \bm Z(J,\Theta)=
 \begin{cases}
 \bm Z_T,&J\le1,\\
 (\zeta_1(J,\theta),\zeta_2(J,\theta)),&1<J<\tau,\\
 (\xi_1,\xi_2),&J\ge\tau .
 \end{cases}\label{eq:map}
\end{equation}

In the root, the two components of $\bm Z_T$ are $\lambda_0^{-1}\sqrt J\sin 2\Theta$ and $d+\lambda_0\sqrt J\cos 2\Theta$, respectively. We use $\lambda_0=0.647$, $d=1.76579215$, and $\tau=325.24484$. The first branch folds the surface interval $|X|\le X_C=\sqrt2h$ onto the contact segment $TC$. Its endpoint $C$ is the mouth where the two free faces separate. Its deepest point $T$ is the image of $X=Y=0$ (Fig.~\ref{fig:geometry}). The transition changes the contour traced by a material semicircle. The outer seed is the identity. A common mixed-coordinate correction acts on all three branches~\cite{BenAmar,Biggins}.

\begin{figure*}[t]
\centering\includegraphics[width=.99\textwidth]{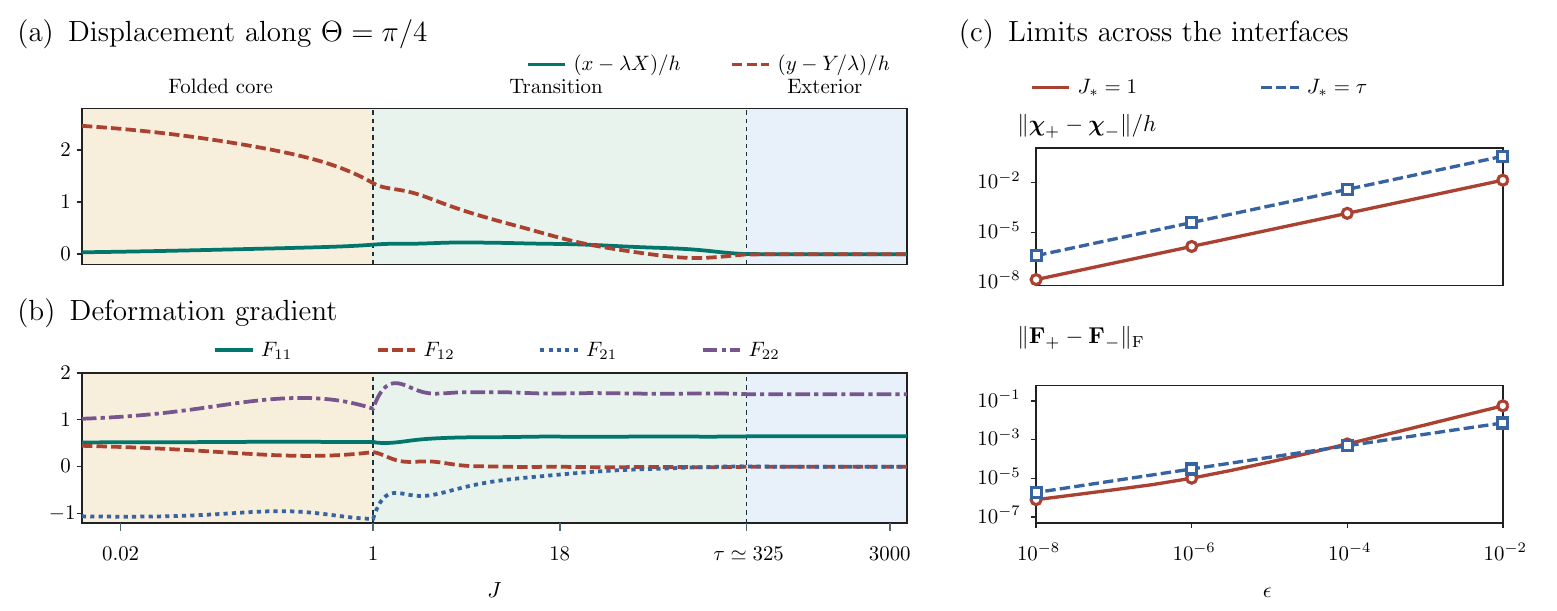}
\caption{Continuity across the two material interfaces at $\lambda_0=0.647$. Along the ray $\Theta=\pi/4$ defined in Fig.~\ref{fig:geometry}(d), dotted lines mark the inner and outer joins. The shaded bands in (a,b) identify the core, transition and exterior. (a) Displacement relative to uniform compression. (b) The four Cartesian components of the deformation gradient on the same ray. (c) Largest two-sided differences in position (top) and gradient (bottom) over 181 angles, including the free surface. The samples on either side of each join are at $J=J_*(1\pm\epsilon)$. The gradient difference uses the Frobenius norm.}\label{fig:field}
\end{figure*}

The common correction is generated by $G(q,z)=qz+q\sum_{j=1}^{54}g_jK_j$, with $K_j=\exp[-(q/\ell_{xj})^2-((z-z_j)/\ell_{yj})^2]$. Given $(u,z)$ from Eq.~\eqref{eq:map}, solve the first relation for $q$ at fixed $z$ and evaluate the second,
\begin{equation}
 u=G_z(q,z),\qquad \Phi(u,z)=\big(q,G_q(q,z)\big).
 \label{eq:mixed}
\end{equation}
The pair $(q,z)$ mixes the output horizontal coordinate of the correction with its input depth. Writing $v=G_q$, we have $\mathrm{d}u\wedge\mathrm{d}z=G_{zq}\,\mathrm{d}q\wedge\mathrm{d}z=\mathrm{d}q\wedge\mathrm{d}v$. Thus the correction preserves area for every choice of coefficients for which the implicit map is regular. The current coordinates are $x/h=\lambda q$ and $y/h=v/\lambda$.

On the contact segment, the mixed map gives the depth explicitly. For $Y=0$, $|X|\le X_C$, put $z_X=d-\lambda_0|X|/(\sqrt2 h)$. Then $q=x=0$ and $\lambda y/h=z_X+\sum_j g_j\exp[-(z_X-z_j)^2/\ell_{yj}^2]$. Opposite labels land at the same depth. At $\lambda_0$, $y_T/h=2.62918$ and $y_C/h=1.46284$. Far away the Gaussians decay and $\bm\chi\to\F_\lambda\mathbf X$. As the remote stretch $\lambda$ varies, the coefficients retain their values at the construction stretch $\lambda_0$.

\textit{Opening the contact.---} For $1<J<\tau$ the horizontal coordinate has four angular harmonics. The vertical coordinate sets the height of the contour center and its vertical extent:

\begin{equation}
 \zeta_1=\sum_{m=1}^4 a_m\sin m\theta,\qquad \zeta_2=c+b\cos\theta .
 \label{eq:contour}
\end{equation}
The first harmonic has horizontal and vertical amplitudes $a_1=\sqrt{2I}\,e^\eta$ and $b=\sqrt{2I}\,e^{-\eta}$. The remaining amplitudes $a_m=\sqrt{2J}\,H_eQ_m$ for $m=2,3,4$ reshape the contour inside the annulus. The radial functions $I$, $\eta$ and $c$, specified explicitly in Sec.~S1~\cite{SM}, set its area, aspect ratio and center height, respectively. Their argument is $s=\ln J/\ln\tau$.

At fixed $J$, the contour angle $\theta$ corresponding to material angle $\Theta$ is determined by the area swept from the symmetry axis. With $D=\zeta_{2,J}\zeta_{1,\theta}-\zeta_{1,J}\zeta_{2,\theta}$, this condition gives
\begin{equation}
 \Theta=H(J,\theta)=\int_0^\theta D(J,t)\dd t .
 \label{eq:angle}
\end{equation}
This makes the area element $D\,\dd J\dd\theta=\dd J\dd\Theta$; the mixed potential preserves area in the second map as well. At the inner join $\theta=2\Theta$ and at the outer join $\theta=\Theta$. In between, $H(J,\pi)=\pi I_J$. The free surface has $H=\pi/2$: it reaches the contact line at $I_J=1/2$ and leaves it when $I_J>1/2$. Just beyond $J=1$, $I/J-1/2\simeq0.0200005\,s^{5/2}$. The remaining opening angle scales as $(J-1)^{3/2}$ while the axial distance to $C$ is linear in $J-1$. Thus $|x|\propto|y-y_C|^{3/2}$, the imposed mouth law measured by Karpitschka \emph{et al.}~\cite{Cusp}. Equations~\eqref{eq:contour} and \eqref{eq:angle} specify how material fills this measured shape.

Mixed-coordinate formulations give exactly incompressible maps~\cite{BenAmar,Biggins}. Numerical solutions~\cite{Coexist} and asymptotic matching~\cite{Ciarletta} connect the folded core to the far field. To make the gradient continuous in our explicit map, we match both Cartesian columns of $\F$ at each boundary of the annulus. At fixed contour parameter $\theta$, the profiles match the adjacent contour and its first two $J$ derivatives. The second derivative matters because $H$ itself contains $\bm\zeta_J$. At $J=1,\tau$ respectively, $H_\theta$ tends to $1/2,1$ and $H_J$ tends to zero. Thus $\theta_\Theta=1/H_\theta$ and $\theta_J=-H_J/H_\theta$ recover both derivatives of the adjacent angular map. Both maps preserve area, so $\det\F=1$ throughout the regular part of the body. Composition with the same smooth $\Phi$ on either side gives
\begin{equation}
 [\bm\chi]_{J_*}=\bm0,\qquad [\F]_{J_*}=\bm0 .
 \label{eq:join}
\end{equation}
For $J_*=1$ and $\tau$, the brackets compare limits at the same material angle. Figure~\ref{fig:field} traces an oblique ray through all three regions and tests both cuts around their entire arc. The root $T$ itself has a direction-dependent limiting gradient. Equation~\eqref{eq:join} enforces kinematic compatibility. An equilibrium crease must also balance force in the bulk and satisfy the traction conditions on its free and contacting faces.

\begin{figure*}[t]
\centering\includegraphics[width=.99\textwidth]{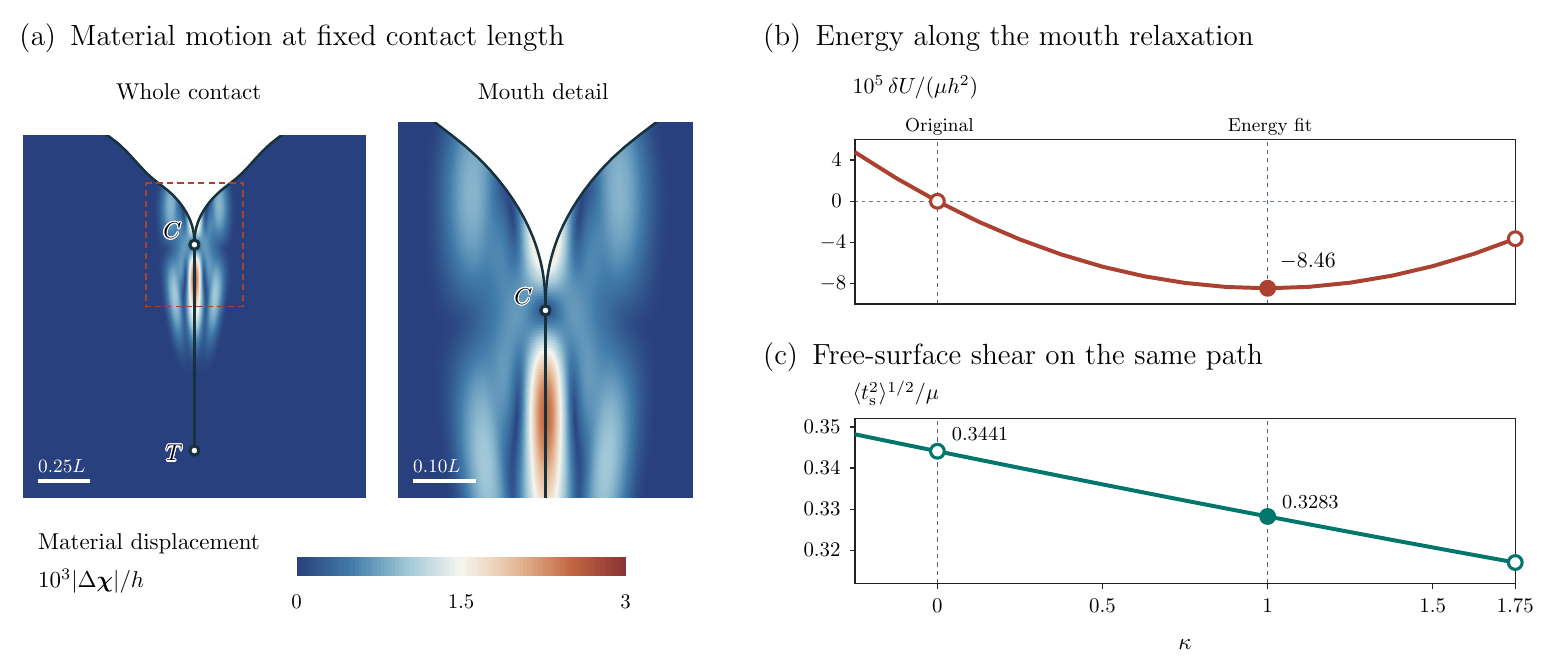}
\caption{A single mouth relaxation at the trial crossing $\lambda_b$. (a) Displacement magnitude between the fitted and original configurations, displayed on the original creased body. The dashed frame is enlarged at right. In both views blue, ivory and red denote $10^3|\Delta\bm\chi|/h=0$, $1.5$ and $3$, respectively. $C$ and $T$ are fixed, $L=|TC|$. (b,c) The two fitted amplitudes are multiplied by the same factor $\kappa$. The energy change $\delta U=U_\kappa-U_0$ and the RMS shear on 48 fixed material labels are evaluated separately. The horizontal dashed line in (b) marks zero energy change. Solid points mark the energy fit. The segments join 17 computed states.}\label{fig:mouth}
\end{figure*}

\textit{Near-root stretches and stresses.---} At the construction stretch $\lambda_0$, the map recovers the angle-doubling root of the coexistence and matched solutions, with limiting stretches $(1/\sqrt2,\sqrt2)$~\cite{Coexist,Ciarletta}. Radial equilibrium gives $\sigma_{\phi\phi}-\sigma_{rr}=3\mu/2$ and a logarithmic pressure at this root. Throughout the finite transition the trial determines $\F$, Green strain and pressure-independent stress differences. Supplemental Figs.~S3 and S4 resolve the root stresses and all three material regions. Absolute normal stresses in the transition require equilibrium.

\textit{Testing stability with an admissible fold.---} Fix the remote displacement and compare the two configurations at rest. A fold that preserves area, respects self-contact without interpenetration, and approaches the same far field is a competitor even if its stresses are out of balance. A single strictly lower energy rules out a global minimum of the flat state. For a \emph{strong local} minimum, every admissible configuration sufficiently close in displacement must also have at least the flat-state energy~\cite{BallMarsden}. Here the fold size $h$ can shrink at fixed $\lambda$. Writing $\bm\chi_{\rm flat}=\F_\lambda\mathbf X$, the displacement perturbation and the elastic energy difference per unit out-of-plane length scale as
\begin{equation}
 \|\bm\chi-\bm\chi_{\rm flat}\|_\infty=O(h),\qquad
 \Delta U=\mu h^2 e_\lambda .
 \label{eq:scaling}
\end{equation} If $e_\lambda<0$, every displacement neighborhood contains a lower-energy surface fold. Its core strain remains finite as $h\to0$, so this test leaves the linear stability threshold and dynamical onset undetermined.

We compute $e_\lambda$ by integrating the pointwise difference in stored energy per unit out-of-plane length and normalizing by $\mu h^2$, with $\mu$ the shear modulus. Hong \emph{et al.} evaluated this total energy difference for a prescribed crease~\cite{Hong}; explicit competitions also exist for compressible blocks~\cite{Cawte}. At the equivalent homogeneous stretch $0.646$ of the sulcus unloading limit~\cite{Unfold}, the original fold still costs $0.29367$ in these units. At Ciarletta's matching stretch $0.637554$~\cite{Ciarletta} the cost falls to $0.07520$. The original trial reaches zero at $\lambda_b\simeq0.63467$ and has strictly lower energy for $\lambda<\lambda_b$. This gives a numerical upper bound of $36.53\%$ on the compression required for loss of strong energetic minimality (Sec.~S2). At equality, the sign is decided by the mouth variation below. Extrusion of a straight fold also recovers the biaxial loading variable of Tallinen \emph{et al.}~\cite{Tallinen}. Supplemental Table S1 gives the benchmarks and the corresponding quantities evaluated on our field.

At the equal-energy stretch $\lambda_b$, the root and transition release $0.16032$ and $0.11719$, while the exterior stores an extra $0.27752$. Subtracting the work of the homogeneous prestress across its inner boundary accounts for $0.27409$, or $98.8\%$, of that exterior excess. These numbers depend on the material cut and on the decay of the trial field (Sec.~S3). The equilibrium analyses resolve an algebraic far field in which the leading incremental stress decays as $r^{-2}$~\cite{Patterns,Song}. Testing relaxation at the mouth requires the energy variation under a displacement localized there.

\textit{Relaxation with both contact endpoints fixed.---} At $\lambda_b$ changing only the scale $h$ leaves the energy difference at zero. Consider instead an area-preserving flow confined to a disk of radius $a<L=|TC|$ about the mouth. It fixes $C$, leaves the root untouched and changes the local stretch at $C$ by $\mathrm{diag}(e^{-t},e^t)$. The two faces remain in contact and the opening exponent stays $3/2$. For the infinitesimal velocity $\bm\eta$ the pressure drops out because $\nabla_x\cdot\bm\eta=0$:

\begin{align}
 \left.\frac{de_{\lambda_b}}{dt}\right|_0
 &=h^{-2}\!\int(\F\F^T):\nabla_x\bm\eta\,\dd^2 X\nonumber\\
 &=-0.01058\qquad(a/L=0.35).\label{eq:variation}
\end{align}

The derivative is also negative for $a/L=0.20$ and $0.50$ (Sec.~S4). We next consider finite displacements with both endpoints fixed. We fit two area-preserving mouth modes to elastic energy and then scale both fitted amplitudes by $\kappa$. Figure~\ref{fig:mouth}(a) tracks the displacement of the same material points from $\kappa=0$ to $1$. The ends of the contact do not move. The tangential displacement along the contact is confined to the neighborhood of the mouth.

At $\lambda_b$ the unrelaxed fold has zero excess energy relative to the flat state. The energy drop in Fig.~\ref{fig:mouth}(b) therefore puts the fitted fold $8.46\times10^{-5}\mu h^2$ \emph{below the flat state} at that same stretch. This strict inequality persists as $h$ shrinks. Two exterior modes tested separately release $0.882\times10^{-5}\mu h^2$ over their own supports. An independent condition comes from the adjoining free surface: its shear traction $\mu\bm t\cdot\F\F^T\bm n$ must vanish at equilibrium. Its RMS on the same 48 material labels falls from $0.3441\mu$ to $0.3283\mu$ at the energy fit. From $\kappa=1$ to $1.75$ the energy rises, while the shear RMS falls further to $0.3171\mu$ [Fig.~\ref{fig:mouth}(c)]. Minimizing energy in these two modes leaves a measurable surface residual.

\begin{figure}[tb]
\centering\includegraphics[width=\columnwidth]{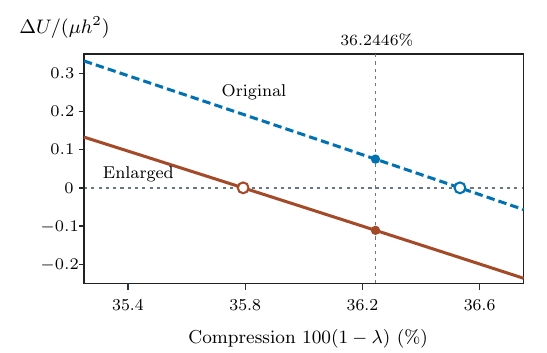}
\caption{Excess elastic energy per unit out-of-plane length at fixed remote compression. Dashed and solid curves use the original and enlarged fields. Open circles mark the crossings of the horizontal dashed line at zero excess energy. Filled circles compare the two energies at the matched-asymptotic stretch of Ref.~\cite{Ciarletta} (vertical line).}\label{fig:bound}
\end{figure}

Allowing both the participating material labels and the current contact length to vary yields the second energy curve in Fig.~\ref{fig:bound}. Supplemental Fig.~S5 shows how the contact segment changes at a common load. Ciarletta's matching solution supplies a common load for the two fold geometries~\cite{Ciarletta}. At that load, $\lambda=0.637554$, the original fold costs $0.07520\,\mu h^2$ and the enlarged trial releases $0.11127\,\mu h^2$ relative to the flat state. The latter crosses zero at $35.7931\%$ compression and has strictly negative excess at $35.8\%$. Its crossing lies $0.45$ percentage points below the matching strain of $36.2446\%$. At the $35.4\%$ unloading benchmark~\cite{Unfold}, consistent with the crease limit studied by Song \emph{et al.}~\cite{Song}, the enlarged fold costs $0.09623\,\mu h^2$. Perturbation-force calculations~\cite{Force} and equilibrium-branch continuation~\cite{Paths} give estimates of the nucleation load and trace equilibrium paths to self-contact, respectively.

At fixed contact length the two mouth modes change the equal-energy stretch by only $3.2\times10^{-6}$, although they measurably relax the free-surface shear. Allowing a wider redistribution of material tightens the numerical bound on strong energetic stability to about $35.79\%$ compression. The bound follows by rescaling a lower-energy crease. Identifying the equilibrium nucleation load also requires a stationary field with the appropriate contact tractions.

\begin{acknowledgments}
The corresponding author, Shengyou Yang, is deeply grateful to Professor Yi-Chao Chen, his doctoral advisor at the University of Houston, for his patient guidance and generous mentorship.
We gratefully acknowledge the support from the National Natural Science Foundation of China (Grants No.12602235 and No.12672204) and the Postdoctoral Fellowship Program (Grade B) of the China Postdoctoral Science Foundation (Grant No. GZB20260483).
\end{acknowledgments}

\end{document}


\begin{center}{\Large\bfseries Supplemental Material}\par\smallskip{\large How Can a Finite Elastic Crease Relax at Fixed Contact Length?}\end{center}
\begin{center}
{\normalsize Lingling Chen\textsuperscript{1,2}\quad Shengyou Yang\textsuperscript{2,*}}\par\smallskip
{\footnotesize\textsuperscript{1}Department of Mechanics, School of Mechanics and Engineering Science, Peking University, Beijing 100871, China\par
\textsuperscript{2}Department of Engineering Mechanics, School of Civil Engineering, Shandong University, Jinan 250061, China\par\smallskip
\textsuperscript{*}Corresponding author\quad\href{mailto:syang_mechanics@sdu.edu.cn}{syang\_mechanics@sdu.edu.cn}\par}
\end{center}

\begin{table}[!htb]
\centering\small\renewcommand{\arraystretch}{1.22}
\caption{Classical benchmarks and tests of the same finite trial field. Energies are per unit out-of-plane length in units of $\mu h^2$.}\label{tab:bench}
\begin{tabular}{@{}>{\raggedright\arraybackslash}p{.165\linewidth}>{\raggedright\arraybackslash}p{.36\linewidth}>{\raggedright\arraybackslash}p{.385\linewidth}@{}}\toprule
\textbf{Quantity} & \textbf{Established result} & \textbf{Evaluation on this field}\\\midrule
Root field & \href{https://doi.org/10.1103/PhysRevLett.111.185701}{Hohlfeld} and \href{https://doi.org/10.1038/s41467-018-02979-6}{Ciarletta} use a folded inner state with angle doubling. & At $\lambda_0=0.647$, $(\Lambda_r,\Lambda_\phi)=(1/\sqrt2,\sqrt2)$ and $\sigma_{\phi\phi}-\sigma_{rr}=3\mu/2$ at leading order.\\
Plane-strain load & \href{https://doi.org/10.1103/PhysRevLett.106.105702}{Unfolding} gives $35.4\%$ local compression on unloading. \href{https://doi.org/10.1038/s41467-018-02979-6}{Matching} gives $\lambda=0.637554$ at nucleation. & The trial still costs $0.29367$ at equivalent homogeneous $\lambda=0.646$ and $0.07520$ at $0.637554$. Its zero is $0.63467$. Allowing the contact labels to vary moves the zero to $0.64207$ (Sec.~S6).\\
Two surface stretches & \href{https://doi.org/10.1103/PhysRevLett.110.024302}{Tallinen et al.} compare patterns at $s_b=\lambda_x\sqrt{\lambda_y}$ and find unfolding near $0.62$ on their 3D meshes. & Extruding a straight fold gives $\lambda_y^{-1}e_{s_b}$ and a zero at $s_b=0.63467$. This reduction compares cross sections of a straight fold.\\
Overall and regional energy & \href{https://doi.org/10.1063/1.3211917}{Hong et al.} compare total energies. \href{https://doi.org/10.1103/PhysRevLett.109.025701}{Hohlfeld and Mahadevan} relate the core cost to prestress work at onset. & At the trial crossing, exterior excess $0.27752$ includes $0.27409$ of homogeneous prestress work across the material cut (Sec.~S3).\\
Mouth opening and stretch & \href{https://doi.org/10.1103/PhysRevLett.119.198001}{Karpitschka et al.} measure the $3/2$ opening exponent. & The exponent is imposed. At fixed contact length the trial admits a negative energy derivative, and the finite relaxation reduces independently evaluated shear (Sec.~S4).\\
\bottomrule\end{tabular}
\end{table}

\section{Reconstructing the deformation in Fig.~1}

Let $s=\ln J/\ln\tau$. The angular harmonics in Eq.~(4) of the Letter have $a_1=\sqrt{2I}\,e^\eta$, $b=\sqrt{2I}\,e^{-\eta}$ and $a_m=\sqrt{2J}\,H_e Q_m$ for $m=2,3,4$. Their radial profiles are
\begin{align*}
 I/J&=1-\tfrac12 f^\alpha+H_I Q_I,\\
 c&=d(E^\gamma+H_eQ_c),\qquad
 \eta=-(\ln\lambda_0)E^\beta+H_eQ_\eta .
\end{align*}
The functions controlling the two joins are
\begin{align*}
 E&=(1-s)^3(1+3s+6s^2), & H_e&=64s^3(1-s)^3,\\
 H_I&=\frac{s^{5/2}(1-s)^3}{(5/11)^{5/2}(6/11)^3}, &
 f&=1-\frac{315}{16}s^{5/2}\left(\frac25-\frac{4s}{7}+\frac{2s^2}{9}\right).
\end{align*}
We use $(\alpha,\beta,\gamma)=(1.4945284,1.1141660,0.8692897)$. Write $Q_i(s)=\sum_{k=0}^{3}q_{ik}P_k(2s-1)$, where the Legendre polynomials satisfy $P_k(1)=1$. The coefficients in the $\eta$ row include the constant and linear terms in the original parameterization. All lengths in the tables are in units of $h$.

\begin{center}\small\begin{tabular}{lrrrr}\toprule
$i$ & $q_{i0}$ & $q_{i1}$ & $q_{i2}$ & $q_{i3}$\\\midrule
$I$ & -0.073265283 & 0.051265737 & 0.035046880 & 0.043091942\\
$\eta$ & -0.299557112 & 0.539592368 & -0.290921421 & 0.116907064\\
$c$ & 0.247233725 & 0.159336780 & 0.170854274 & -0.099475181\\
$2$ & 0.077426509 & -0.264215566 & 0.086325903 & -0.054902945\\
$3$ & -0.066567728 & 0.261830095 & -0.115741306 & 0.094732006\\
$4$ & -0.011102956 & -0.034860706 & -0.005766870 & -0.011710200\\
\bottomrule\end{tabular}\end{center}

Each indexed entry below specifies one Gaussian in $G$ by its two widths, vertical center and signed amplitude. The left block lists terms 1--27 and the right block terms 28--54. The tabulated coefficients are rounded.

{\small\setlength{\tabcolsep}{2.6pt}
\begin{longtable}{rrrrr@{\hspace{12pt}}rrrrr}\toprule
$j$ & $\ell_{xj}$ & $\ell_{yj}$ & $z_j$ & $g_j$ & $j$ & $\ell_{xj}$ & $\ell_{yj}$ & $z_j$ & $g_j$\\\midrule\endhead
1 & 0.5 & 0.5 & 1.3657921 & -0.09966536 & 28 & 0.2 & 0.2 & 1.1187921 & -0.01388063\\
2 & 0.5 & 0.5 & 1.7657921 & -0.10814659 & 29 & 0.4 & 0.2 & 1.1187921 & 0.03184763\\
3 & 0.5 & 0.5 & 2.1657921 & -0.13226526 & 30 & 0.2 & 0.4 & 1.1187921 & 0.00791691\\
4 & 1 & 1 & 0.9657921 & -8.14485444 & 31 & 0.5 & 0.5 & 1.1187921 & -0.27739076\\
5 & 1 & 1 & 1.7657921 & -0.62112586 & 32 & 1 & 0.5 & 1.1187921 & -0.72807377\\
6 & 1 & 1 & 2.5657921 & -0.09191060 & 33 & 0.5 & 1 & 1.1187921 & 1.12834694\\
7 & 2 & 2 & 0.1657921 & -0.29092447 & 34 & 1 & 1 & 1.1187921 & 8.84604334\\
8 & 2 & 2 & 1.7657921 & 0.01911215 & 35 & 2 & 1 & 1.1187921 & 0.52768943\\
9 & 2 & 2 & 3.3657921 & 0.10946494 & 36 & 1 & 2 & 1.1187921 & -0.38223353\\
10 & 4 & 4 & -1.4342079 & -0.04101044 & 37 & 0.784 & 0.28 & 0.9227921 & 0.06427608\\
11 & 4 & 4 & 1.7657921 & -0.01529227 & 38 & 0.784 & 0.28 & 1.2027921 & 0.10283158\\
12 & 4 & 4 & 4.9657921 & 0.00717068 & 39 & 0.784 & 0.28 & 1.4687921 & 0.05855871\\
13 & 8 & 8 & -4.6342079 & -0.18542913 & 40 & 1.96 & 0.7 & 0.6287921 & -0.23203078\\
14 & 8 & 8 & 1.7657921 & 0.20995890 & 41 & 1.96 & 0.7 & 1.3287921 & -0.36431437\\
15 & 8 & 8 & 8.1657921 & -0.04378090 & 42 & 1.96 & 0.7 & 1.9937921 & 0.04511813\\
16 & 0.5 & 1 & 0.9657921 & -0.86552014 & 43 & 4.48 & 1.6 & -0.0012079 & -0.02453726\\
17 & 0.5 & 1 & 1.7657921 & 0.04100380 & 44 & 4.48 & 1.6 & 1.5987921 & 0.02277182\\
18 & 0.5 & 1 & 2.5657921 & -0.01647026 & 45 & 4.48 & 1.6 & 3.1187921 & 0.00945682\\
19 & 1 & 0.5 & 1.3657921 & -0.41135435 & 46 & 1.75 & 3.5 & -1.3312079 & 0.34559118\\
20 & 1 & 0.5 & 1.7657921 & -0.83666705 & 47 & 1.75 & 3.5 & 2.1687921 & -0.20688842\\
21 & 1 & 0.5 & 2.1657921 & -0.28705569 & 48 & 1.75 & 3.5 & 5.4937921 & 0.02479298\\
22 & 1 & 2 & 0.1657921 & 1.03646987 & 49 & 12 & 6 & -3.0812079 & 0.00498046\\
23 & 1 & 2 & 1.7657921 & 0.15522527 & 50 & 12 & 6 & 2.9187921 & 0.08236293\\
24 & 1 & 2 & 3.3657921 & 0.00717479 & 51 & 12 & 6 & 8.6187921 & 0.06834215\\
25 & 2 & 1 & 0.9657921 & 0.06172812 & 52 & 9.6 & 12 & -7.2812079 & -0.00528080\\
26 & 2 & 1 & 1.7657921 & -0.20934556 & 53 & 9.6 & 12 & 4.7187921 & -0.12981977\\
27 & 2 & 1 & 2.5657921 & 0.20056320 & 54 & 9.6 & 12 & 16.1187921 & 0.05112429\\
\bottomrule\end{longtable}}

\renewcommand{\thefigure}{S\arabic{figure}}
\begin{figure}[!htbp]\centering\includegraphics[width=.99\linewidth]{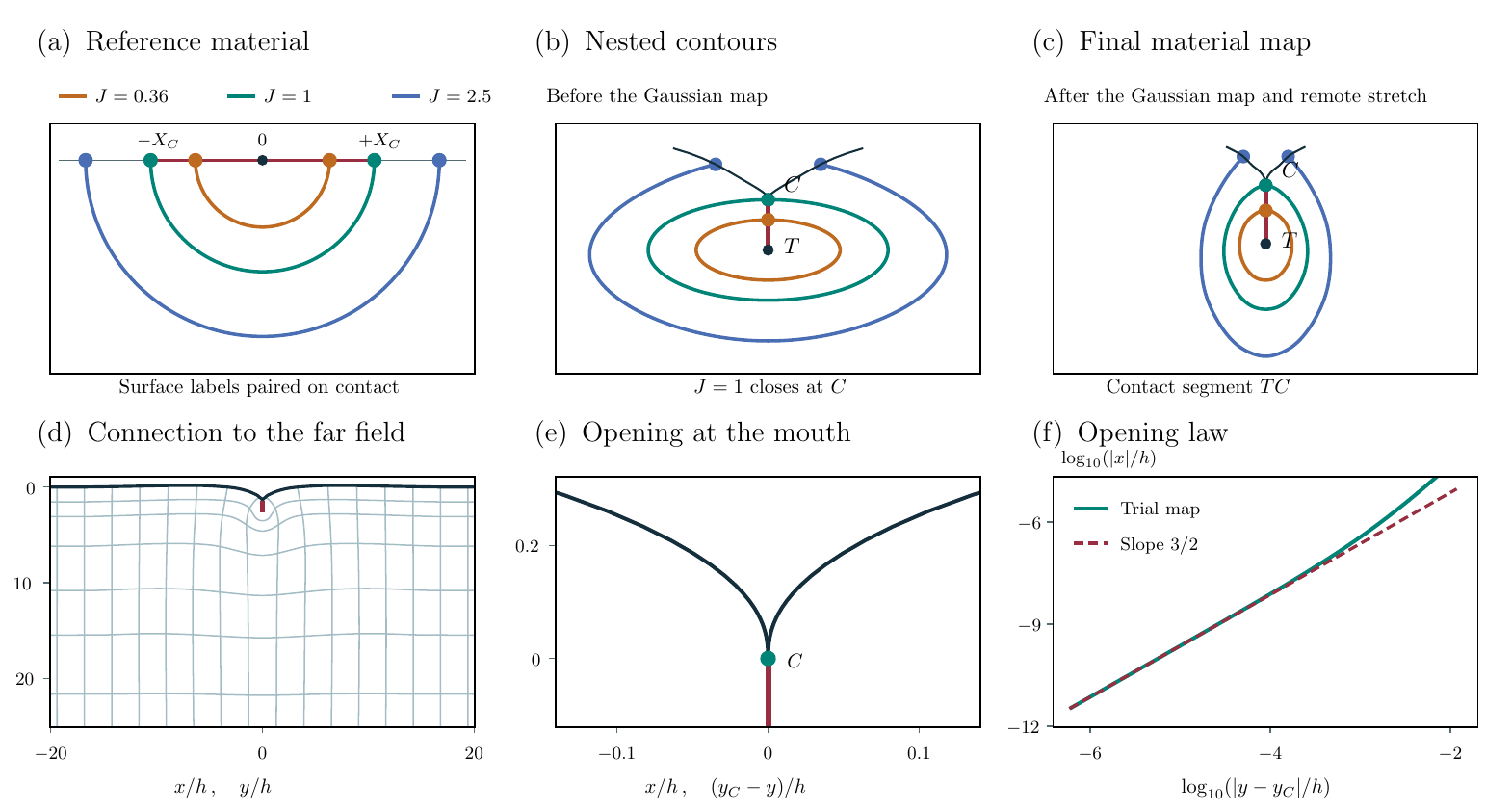}
\caption{Material coordinates underlying Letter Fig.~1. (a--c) The same semicircles at $J=0.36,1,2.5$ before folding, after $\bm Z$, and after the full map $\bm\chi$. (d) The outer material grid approaches uniform compression. (e,f) The opening at $C$ and its asymptotic $3/2$ power law. The dashed line is a slope guide anchored at the smallest plotted distance.}\label{fig:contours}
\end{figure}

For the last step of the map, the Gaussian kernel gives the explicit derivatives
\begin{align*}
 G_z(q,z)&=q\left[1-2\sum_jg_jK_j(z-z_j)/\ell_{yj}^2\right],\\
 G_q(q,z)&=z+\sum_jg_jK_j(1-2q^2/\ell_{xj}^2).
\end{align*}
Thus $G_z=u$ is a scalar inversion and $G_q$ gives the second coordinate in Eq.~(3) of the Letter.

\paragraph{Evaluating the intermediate angle.}
For $1<J<\tau$ the angular integral in the Letter reduces to a sum of sines. With primes denoting $J$-derivatives, let $S_n(\theta)=\sin(n\theta)/n$ for $n>0$ and $S_0(\theta)=\theta$. At fixed $J$ solve the scalar equation
\begin{align*}
 \Theta=\sum_{m=1}^4 \bigg[
  c'a_m\sin(m\theta)
 +\tfrac12(ma_m b'+b a_m')S_{m-1}(\theta)
 +\tfrac12(ma_m b'-b a_m')S_{m+1}(\theta)\bigg].
\end{align*}
Use the positive half $0\le\theta\le\pi$ for $X\ge0$ and reflect for $X<0$. Substitution into $(\zeta_1,\zeta_2)$ yields $(u,z)$. The two derivatives above give the second inversion, and the surface contact trace follows Eq.~(3) of the Letter. At $\lambda_0$, for instance, $(X/h,Y/h)=(1,1)$ gives $(x/h,y/h)=(0.82921,2.90894)$.

\paragraph{Jacobian and contact.} In the transition, differentiating $H(J,\theta)=\Theta$ gives $\theta_\Theta=1/D$ and $\theta_J|_\Theta=-H_J/D$. The columns of the seed gradient in the orthonormal radial and angular reference basis are

\begin{equation}
 \bm v_R=\sqrt{2J}(\bm\zeta_J-\bm\zeta_\theta H_J/D),\qquad
 \bm v_\Theta=\bm\zeta_\theta/(\sqrt{2J}D).
 \label{eq:seedgrad}
\end{equation}

The transformation of angles yields a unit Jacobian. For $u=G_z(q,z)$, $v=G_q(q,z)$ the second map has gradient

\begin{equation}
 D\Phi=\begin{pmatrix}1/G_{qz}&-G_{zz}/G_{qz}\\
 G_{qq}/G_{qz}&G_{qz}-G_{qq}G_{zz}/G_{qz}\end{pmatrix},\qquad \det D\Phi=1.
\end{equation}

The total gradient is $\F=\F_\lambda D\Phi\,D\bm Z$ in Cartesian coordinates. The Gaussian chart has a conservative numerical enclosure $G_{qz}>0.0502373$ over the plane. For the nested contours, checks at 10,001 radii and 257 angles gave $D\ge0.397309$ and $\zeta_1/\sin\theta\ge1.5456$ (with endpoint limits). These are numerical checks of nesting and absence of bulk overlap. At $J=1^+$, $K_m=\alpha/(5n_f)+Q_I(0)/n_h=0.0200005$, with $n_f=16/315$. Along the surface, $(I_J-1/2)/s^{3/2}$ remains positive at all sampled radii in the transition. At the construction load, $(y_T/h,y_C/h)=(2.629181,1.462835)$. Supplemental Fig.~S1(f) uses $10^{-6}\leq J-1\leq0.02$ on the positive free face. The negative face is its reflection.

\paragraph{From the mixed angle to the opening law.}
The reference polar map has absolute Jacobian $R$, hence $\dd^2\xi=R\dd R\dd\Theta=\dd J\dd\Theta$. At fixed $J$ the contour contributes $D\dd J\dd\theta$. Equating material areas swept out from the symmetry axis gives $H_\theta=D$ and $H(J,0)=0$. On the positive free face write $\theta_s=\pi-\delta$ and $I'=dI/dJ$. Integrating the sine representation above to $\pi$ keeps only $S_0$, so $H(J,\pi)=\pi(a_1b)'/2=\pi I'$. The mean value theorem then gives
\[
 \pi(I'-1/2)=H(J,\pi)-H(J,\theta_s)
      =D(J,\bar\theta)\delta,\qquad \theta_s<\bar\theta<\pi .
\]
From $I/J=1/2+K_m s^{5/2}+O(s^{7/2})$ and $J\,ds/dJ=1/\ln\tau$, it follows that $I'-1/2\sim5K_m s^{3/2}/(2\ln\tau)$. At the inner cut $D\to1/2$, so $\delta$ has the same exponent. There $\partial_\theta\zeta_1(J,\pi)$ has a finite nonzero limit and the axial trace has a nonzero $J$ derivative. Thus $|u|=O(\delta)$ with nonzero leading coefficient, whereas axial distance grows linearly in $J-1$. The smooth, reflection-symmetric map $\Phi$ has nonzero transverse and axial stretches at $C$. It preserves the resulting $|x|\propto|y-y_C|^{3/2}$ law in the current configuration.

\paragraph{Two-sided limits in Letter Fig.~2.}
At fixed $\theta$, continue the adjacent core and exterior contour parametrizations into the annulus for comparison:
\[
 \bm\zeta_{\rm i}=(\lambda_0^{-1}\sqrt J\sin\theta,\ d+\lambda_0\sqrt J\cos\theta),
 \qquad \bm\zeta_{\rm o}=\sqrt{2J}(\sin\theta,\cos\theta).
\]
Set $v=s$ at the inner cut and $v=1-s$ at the outer cut. For $k=0,1,2$ the radial profiles at the start of Sec.~S1 give $\partial_J^k(\bm\zeta-\bm\zeta_{\rm i,o})=O(v^{\nu-k})$, uniformly in $\theta$, also after tangential differentiation. At the inner cut $\nu=5/2$ comes from $I/J-1/2$. At the outer cut $\nu=\min(3,3\alpha,3\beta,3\gamma)=3\gamma=2.60787$ for the stated exponents. The cubics are bounded and only finitely many angular modes occur. For these comparison contours $D$ is identically $1/2$ or $1$ and $H_J=0$. Thus $D$ and $H_J$ approach the corresponding values on each cut. Substitution in Eq.~\eqref{eq:seedgrad} yields identical radial and tangential gradient columns in the common reference basis. Multiplication by $\F_\lambda D\Phi$ preserves both limits. The argument applies on each material face up to its own endpoint; opposite labels that meet on the contact belong to separate sheets.

For the numerical check we evaluate the two branches at $J_\pm=J_*(1\pm\epsilon)$ for 181 angles uniformly spaced on $[-\pi/2,\pi/2]$. We take the maximum over these labels separately for $|\bm\chi_+-\bm\chi_-|/h$ and $\|\F_+-\F_-\|_{\rm F}$. At $\epsilon=10^{-8}$ the respective pairs are $(1.42\times10^{-8},7.93\times10^{-7})$ on the inner cut and $(3.94\times10^{-7},1.87\times10^{-6})$ on the outer cut. These are differences at separated points. Figure~2(c) of the Letter varies the separation over six decades. The endpoint argument gives the limiting jump at every angle.

\paragraph{Classical root limit.}
Write $R_0=hR$ and measure the current polar coordinates $(r,\phi)$ from $T$. At $\lambda_0$ the derivative of the Gaussian map at the root is the identity. The leading field is the classical fold shared by the coexistence and matched-asymptotic constructions (Table~\ref{tab:bench}):

\begin{align}
 &r\sim R_0/\sqrt2,\qquad \phi\to 2\Theta,\nonumber\\
 &
 (\Lambda_r,\Lambda_\phi)=(1/\sqrt2,\sqrt2),\nonumber\\
 &(E_{RR},E_{\Theta\Theta},E_{R\Theta})=(-1/4,1/2,0).
 \label{eq:tipstrain}
\end{align}

The same leading map, in tip-centered coordinates, has mixed potential $\Psi_T=x\sqrt{2Y^2-x^2}/2$ on a regular sheet, with $X=\Psi_{T,Y}$ and $y=\Psi_{T,x}$. Equation~\eqref{eq:tipstrain} gives limiting principal stretches and Green strains in the local polar frames. For the classical equilibrated leading field, $\bm\sigma=\mu\F\F^T-p\mathbf I$ and radial force balance give

\begin{align}
 p_T&=p_*+\tfrac32\mu\ln(\ell/r),\qquad \sigma_{r\phi}=0,\nonumber\\
 \sigma_{rr}&=\mu/2-p_T,\quad \sigma_{\phi\phi}=2\mu-p_T,
 \quad\sigma_{33}=\mu-p_T .\label{eq:tipstress}
\end{align}

Here 3 denotes the direction along the crease. Both in-plane normal stresses diverge in compression as $r\to0$, while their difference remains $3\mu/2$. Matching fixes the pressure level at a reference radius $\ell$. Throughout the trial one can calculate $\F=\F_\lambda D\Phi\,D\bm Z$, $\mathbf E=(\F^T\F-\mathbf I)/2$, and the pressure-independent stress differences. Extending $p_T$ across the finite transition would require equilibrium of that transition. At the trial energy crossing $\lambda_b$ the frozen root is additionally stretched by $\F_{\lambda_b}\F_{\lambda_0}^{-1}$, so Eq.~\eqref{eq:tipstress} is used only for the classical root at $\lambda_0$.

\paragraph{Strain and the symmetry-axis check (Fig.~S2).}
The color is the larger eigenvalue of $(\F^T\F-\mathbf I)/2$, evaluated at material cell centers and displayed on the mapped cells. On $X=0$ the plotted strains are $(F_{11}^2-1)/2$ and $(F_{22}^2-1)/2$. Within $J\le1$, $z=d+\lambda_0 R/\sqrt2$ on this ray and $F_{11}=\sqrt2(\lambda/\lambda_0)/G_{qz}(0,z)$. Solving $F_{11}=1$ gives the first root $R=0.82400368$ at $\lambda_0$; substitution into the full map gives $y/h=3.32962863$. The two components also vanish near $R=1.42621$ and $1.43694$ in this particular interpolation. The existence argument requires only one crossing. At the far end of the plotted ray the limiting components are $(\lambda_0^2-1)/2=-0.29070$ and $(\lambda_0^{-2}-1)/2=0.69443$.

\begin{figure}[!htbp]\centering\includegraphics[width=.99\linewidth]{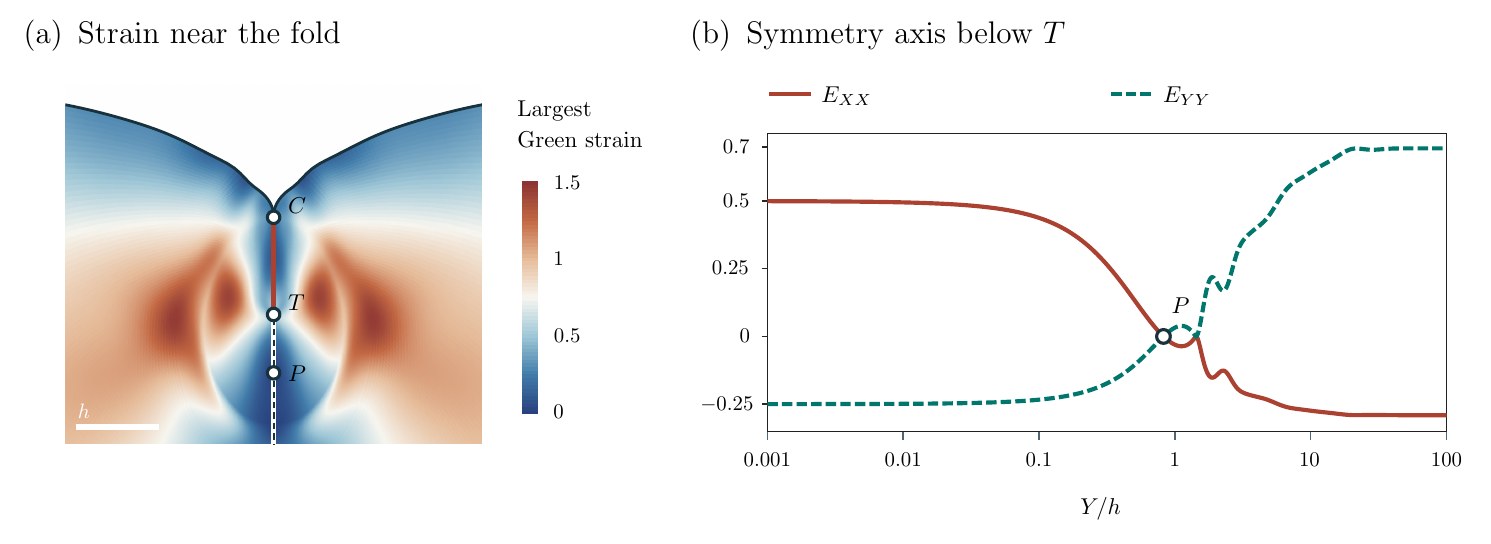}
\caption{Strain computed from the full map at $\lambda_0=0.647$. (a) Largest in-plane principal Green strain in the current configuration. The red segment is self-contact. The dashed ray starts at the root $T$ and runs into the solid. (b) Horizontal and vertical Green strains on that ray, plotted against reference depth $Y/h$. At the marked crossing $P$ both components vanish. The color scale in (a) runs from blue at zero strain through ivory at $0.75$ to red at $1.5$ (upper limit).}\label{fig:straincheck}
\end{figure}

\section{Elastic and kinetic energy of the fixed trial}

\begin{gather*}
 \bm v=\Phi\circ\bm Z,\quad
 A=\int(|\nabla v_1|^2-1)\dd^2\xi,\quad B=\int(|\nabla v_2|^2-1)\dd^2\xi ,\\
 \qquad e_\lambda=\tfrac12(\lambda^2 A+\lambda^{-2}B),\quad
 \lambda_b=(-B/A)^{1/4}.
\end{gather*}

In plane strain, the incompressible neo-Hookean energy is $W(\F)=\mu(\F:\F-2)/2$ with the two-dimensional gradient. Subtract $W(\F_\lambda)$ pointwise and use $\dd^2 X=h^2\dd^2\xi$. This yields the row integrals $A,B$ above, with area measure $D\,\dd J\dd\theta$ in the transition. We evaluated both integrals at successively higher radial and angular quadrature orders, including the exterior out to $R=160$. At the finest order, the determinant and scalar-inversion residuals are below $10^{-12}$. Cartesian finite differences at eight off-tip points agree with the gradient within $6.2\times10^{-10}$. The Gaussian tail beyond the cutoff is negligible to the precision shown.

\begin{center}\begin{tabular}{rrrrr}\toprule
Radial order & Angular order & $A$ & $B$ & $\lambda_{\rm trial}$\\\midrule
96 & 115 & 20.6001797 & -3.3424504 & 0.63467076\\
160 & 192 & 20.6001991 & -3.3424700 & 0.63467154\\
240 & 288 & 20.6002025 & -3.3424734 & 0.63467168\\
320 & 384 & 20.6002033 & -3.3424742 & 0.63467171\\
\bottomrule\end{tabular}\end{center}

\paragraph{Strict comparison and the size of the competitor.}
Let $\bm\chi_{\rm hom}=\F_\lambda\mathbf X$. Write $\bm v$ for either dimensionless shape, original or mouth-relaxed, and put $\bm w(\bm\xi)=\bm v(\bm\xi)-\bm\xi$. The displacement perturbation decays at infinity and is bounded. For each shape, the same change of variables gives
\[
 \|\bm\chi_h-\bm\chi_{\rm hom}\|_\infty
   =h\|\F_\lambda\bm w\|_\infty,\qquad
 \Delta U(h)=\int_{Y\ge0}\!\left[ W(D\bm\chi_h)-W(\F_\lambda)\right]\dd^2X
   =\mu h^2 e_\lambda .
\]
Thus for any displacement tolerance one can choose a small enough $h$ while preserving the sign of $\Delta U$. The contact endpoints are fixed \emph{within} each mouth relaxation; the resulting fold and its contact segment are rescaled together when testing the flat state. The admissible class allows frictionless surface self-contact without bulk overlap. Section~S1 gives geometric and numerical checks for the map. The localized gradient perturbation is of order one. The uniform state can still satisfy the equilibrium equations after it loses strong local minimality.

The original shape has $A>0$, $B<0$, with $e_\lambda<0$ for $\lambda<\lambda_b$. At its computed crossing $\lambda_b=0.6346717067$ the homogeneous remote stress is $\sigma_{xx}=\mu(\lambda_b^2-\lambda_b^{-2})=-2.080\mu$. Equality for the original shape alone supplies no strictly lower competitor. At that same load the relaxed shape gives $e_{\lambda_b}\simeq-8.46\times10^{-5}$ (Sec.~S4). A negative first variation at the equal-energy crease establishes the same strict comparison for sufficiently small positive variations. The comparison with the stationary flat state takes both initial velocities to be zero, so the kinetic energies vanish. When the fold scale changes at a prescribed rate $\dot h$, the kinetic energy of the resulting motion enters the comparison.

For the straight, extruded crease under two imposed surface stretches, the two in-plane row terms acquire the weights $\lambda_x^2$ and $(\lambda_x\lambda_y)^{-2}$. The unchanged axial term cancels per unit reference length, giving the biaxial reduction used in the comparison with Tallinen \emph{et al.}

To obtain the moving-fold comparison, write $\bm w=\bm v-\bm\xi$ and differentiate $\bm\chi=h\F_\lambda\bm v(\mathbf X/h)$ at a fixed material point. For $c_s=\sqrt{\mu/\rho}$ this gives

\begin{align}
 \dot{\bm\chi}&=\dot h\,\F_\lambda(\bm w-D\bm w\,\bm\xi),\qquad
 M_\lambda=\int|\F_\lambda(\bm w-D\bm w\,\bm\xi)|^2\dd^2\xi,\\
 \frac{\Delta (U+K)}{\mu h^2}
 &=e_\lambda+\tfrac12(\dot h/c_s)^2 M_\lambda .
\end{align}

At $\lambda=0.630$, $M_\lambda=380.41323$ and $e_\lambda=-0.1226155$. Taking $|\dot h|=0.01c_s$ gives $\Delta(U+K)/(\mu h^2)=-0.103595$. This number compares two instantaneous states with the same imposed boundary displacement.

\section{Prestress work on an internal material boundary}

Let $\bm w(\bm\xi)=\bm v(\bm\xi)-\bm\xi$ and $D\bm w=\partial\bm w/\partial\bm\xi$. The homogeneous normal traction vanishes for $p_0=\mu\lambda^{-2}$, which fixes the nominal stress $\mathbf P_0=\mu\F_\lambda-p_0\F_\lambda^{-T}$. Subtract the affine work from the stored-energy difference on a material set $S$. With all energies in units of $\mu h^2$, the two integrals and their difference are
\begin{align}
 e_S &=\mu^{-1}\int_S [W(\F_\lambda D\bm v)-W(\F_\lambda)]\dd^2\xi ,\\
 b_S &=\mu^{-1}\int_S\mathbf P_0:\F_\lambda D\bm w\dd^2\xi
     =(\lambda^2-\lambda^{-2})\int_{\partial S} w_1 n_1\dd s,\qquad
 q_S=e_S-b_S .
\end{align}
The area constraint on $\mathbf I+D\bm w$ gives $\mathrm{tr}(D\bm w)=-\det D\bm w$ in two dimensions, so the same relative excess has a purely quadratic integrand,
\[
 q_S=\int_S\left\{\tfrac12\lambda^2|\nabla w_1|^2+
 \tfrac12\lambda^{-2}|\nabla w_2|^2-\lambda^{-2}\det D\bm w\right\}\dd^2\xi .
\]
The subtracted quantity is the flux of the constant homogeneous nominal stress acting on the displacement perturbation. Neither the unknown actual traction on the shell nor a pressure fitted to an inhomogeneous field enters it. The flat boundary has $n_1=0$. The present rapidly decaying trial has vanishing flux at infinity. Consequently $\sum_S b_S=0$. Equilibrated algebraic displacement tails may carry a nonzero limiting flux. The inner and outer matching calculation of E. Hohlfeld and L. Mahadevan, Phys. Rev. Lett. \textbf{109}, 025701 (2012), discusses this prestress work for an equilibrium sulcus.

We computed the flux directly on the two dimensionless semicircles, $R=\sqrt{2}$ and $\sqrt{2\tau}$, by integrating
\[
 I(R)=R\int_{-\pi/2}^{\pi/2}
   w_1(R\sin\Theta,R\cos\Theta)\sin\Theta\,\dd\Theta .
\]
The three shell integrals of $\partial_1w_1$ are $I(\sqrt{2})$, $I(\sqrt{2\tau})-I(\sqrt{2})$, and $-I(\sqrt{2\tau})$. Orders 96 and 192 give $(-0.71470919,\,0.84649622,\,-0.13178703)$ to the digits shown. A separate bulk integration at radial and angular orders $(112,144)$ agrees within $7.4\times10^{-6}$ in each region.

\begin{center}\begin{tabular}{llrrr}\toprule
Stretch & Quantity & Inner & Transition & Exterior\\\midrule
0.6346717 & $e_S$ & $-0.16032$ & $-0.11719$ & $+0.27752$\\
          & $b_S$ & $+1.48643$ & $-1.76051$ & $+0.27409$\\
          & $q_S$ & $-1.64675$ & $+1.64332$ & $+0.00344$\\[2pt]
0.6375540 & $e_S$ & $-0.14605$ & $-0.05281$ & $+0.27406$\\
          & $b_S$ & $+1.46780$ & $-1.73845$ & $+0.27065$\\
          & $q_S$ & $-1.61385$ & $+1.68564$ & $+0.00341$\\[2pt]
0.6470000 & $e_S$ & $-0.09980$ & $+0.15618$ & $+0.26298$\\
          & $b_S$ & $+1.40816$ & $-1.66781$ & $+0.25965$\\
          & $q_S$ & $-1.50796$ & $+1.82400$ & $+0.00332$\\\bottomrule
\end{tabular}\end{center}
The signed stored excess can be substantial even when the relative excess is small. At the crossing, $b_S/e_S=0.98761$ in the exterior. Both the regional numbers and this ratio depend on the placement of the cut and on the specified material field. Only a variation of the field itself tests stationarity.

\section{Local stationarity and free-surface traction}

All variations in this section use the same baseline at $\lambda_b=0.6346717067$ and $h=1$ in computational coordinates.

\paragraph{Infinitesimal physical-space variation.}
The flow in Eq.~\eqref{eqsm:velocity} below acts \emph{after} the remote stretch. Its support is a disk in the actual deformed plane, centered at $C$. Reflection symmetry about the contact axis makes that axis invariant under the flow, which is the identity outside the disk. Write $\mathbf B=\mathbf F\mathbf F^T$ and evaluate the spatial derivatives at the current point. With $t$ denoting a dimensionless flow parameter, one obtains
\begin{align}
 \boldsymbol\eta&=(-\psi_v,\psi_u),\qquad\psi=uv[1-(u^2+v^2)/a^2]_+^4,\label{eqsm:velocity}\\
 \frac{1}{\mu}\frac{dU}{dt}\bigg|_{0}
 &=\int [(B_{22}-B_{11})\psi_{uv}+B_{12}(\psi_{uu}-\psi_{vv})]\,d^2X .
\end{align}
The parameter is unrelated to the growth velocity in the kinetic energy calculation. The table gives $(\mu h^2)^{-1}dU/dt$.
\begin{center}\begin{tabular}{rrrr}\toprule
Order & $a/L=0.2$ &$a/L=0.35$ &$a/L=0.5$\\\midrule
$160,192$&$-0.003348$&$-0.010571$&$-0.008626$\\
$230,276$&$-0.003345$&$-0.010578$&$-0.008618$\\\bottomrule
\end{tabular}\end{center}

\paragraph{Why the energy derivative requires no pressure.}
Let $\varphi_t$ be the flow of $\bm\eta$ in current coordinates and $\bm\chi_t=\varphi_t\circ\bm\chi$. The flow equation and Jacobi's identity give
\[
 \partial_t\det D\varphi_t=
 (\nabla\!\cdot\!\bm\eta)(\varphi_t)\det D\varphi_t=0,\qquad
 \left.\partial_t\F_t\right|_0=(\nabla\bm\eta)\F .
\]
The identity initial map therefore preserves area at every $t$. In the orthonormal $(u,v)$ frame centered at $C$, differentiating $\bm\eta=(-\psi_v,\psi_u)$ gives
\[
 \nabla\bm\eta=\begin{pmatrix}-\psi_{uv}&-\psi_{vv}\\
 \psi_{uu}&\psi_{uv}\end{pmatrix},\qquad
 \mu^{-1}\partial_t W|_0
 =\F:(\nabla\bm\eta)\F=\mathbf B:\nabla\bm\eta .
\]
The trace vanishes pointwise, so a pressure term contracts to zero. Substitution gives the integrand above, including the sign of the shear contribution. The velocity vanishes at $C$ and its flow stays on the contact axis there. The support radius $a<L$ leaves $T$ fixed. Stationarity under this flow requires $dU/dt=0$ at $t=0$.

\paragraph{Finite regional controls.}
The finite comparison uses a separate map $U$ inserted as $\Phi\circ U\circ\bm\zeta$. This order makes the support of the exterior perturbation exactly identifiable in the reference coordinates: the input to $U$ is already the identity for $J\ge\tau$. For input $(u,z)$ solve $u=G_z(s,z)$ and return $(s,G_s(s,z))$ with
\[
 G=sz+\sum_{j\in{\cal A}}\alpha_j\,\psi_j(s,z)/N_j,\qquad |\alpha_j|\le0.43 .
\]
The normalization satisfies $N_j\ge\max|\psi_{j,sz}|$. With two modes, $G_{sz}\ge0.14$ everywhere. This gives a global, area-preserving change of chart: both triangular scalar inversions are monotone and equal the identity at infinity. The origin of the mouth modes is $(0,z_C)$ where $z_C=d-\lambda_0$ is the mouth in the intermediate chart. Its distance from the root is $\lambda_0$. For $j=1,2$ set
\[
 q=z-z_C,\quad \psi_j=sq\,[1-(s^2+q^2)/a_j^2]_+^4,\qquad
 (a_1,a_2)=(0.35,0.65)\lambda_0 .
\]
For $j=3,4$ set $R_f=\sqrt{2\tau}$, $w=(s^2+z^2)/R_f^2$,
$b_3=1.6^2$, $b_4=2.4^2$, and $u_j=(w-1)/(b_j-1)$. The exterior profiles are
\[
 \psi_j=sR_f[4u_j(1-u_j)]^4\quad(1\le w\le b_j),\qquad
 \psi_j=0\quad\text{otherwise}.
\]
Each generator is odd in $s$. The mouth map fixes both $C$ and $T$, and the exterior map is the identity near contact. We vary the amplitudes of the mouth modes $\{1,2\}$ and the exterior modes $\{3,4\}$ in separate pairs. Their physical support areas differ.

For the mouth modes, writing $k(w)=(1-w)^4$, extrema of $|\psi_{sz}|$ are bounded by the larger of $\max|k+2wk'|$ and $\max|k+2wk'+w^2k''|$ on $[0,1]$. For an exterior profile $k(w)$ the bound used is $2\sqrt{b_j}(\max|k'|+2b_j\max|k''|)$. Polynomial extrema were evaluated at endpoints and real derivative roots and increased by one part per million. This gives $N=(1.000001,1.000001,223.24932,81.93656)$. The largest fitted amplitude in magnitude is $0.010609$, below the imposed limit of $0.43$.

The objective was the signed change in energy relative to the baseline at fixed $\lambda_b$. We used bounded L-BFGS-B starting from zero with $84$ radial and $110$ angular nodes per panel. The exterior integral is split at $R_f,1.6R_f,2.4R_f$. In each panel we integrate differences of squared row norms at identical material points. This resolves the small energy change without subtracting separately integrated large energies. Free-face tractions were not included in the objective. Each fitted coefficient pair was held fixed to independently refine the integrals, calculate its energy crossing, and evaluate the free-face shear.
\begin{center}\small\begin{tabular}{lrrrr}\toprule
Control & $\alpha_i$ & $\alpha_j$ & $-\delta e_{\lambda_b}\times10^5$ & Crossing\\\midrule
Mouth    & $0.0106090$ & $0.0103887$ & 8.4605 & 0.63467494\\
Exterior & $-0.0002568$& $-0.0001488$& 0.8822 & 0.63467204\\
\bottomrule
\end{tabular}\end{center}
At orders $(160,192),(230,276),(310,372)$ the dimensionless energy released, multiplied by $10^5$, was $(8.4622,8.4571,8.4605)$ for the mouth pair and $(0.8822,0.8822,0.8822)$ for the exterior pair. The mouth modes release more energy than the exterior modes at all three quadrature orders.

\paragraph{Independent surface condition.}
On the free face let $\bm t$ be the normalized first Cartesian column of $\mathbf F$ and choose a unit normal $\bm n$ by a quarter turn. The root-mean-square of $\bm t\cdot\mathbf F\mathbf F^T\bm n$ on fixed material labels must vanish at equilibrium. This diagnostic is a discrete RMS in the reference labels and uses no pressure or fitted shear values. We use 48 equally spaced positive-side points for each window, $1.005\le X/(\sqrt{2}h)\le1.30$ and $1.005\le X/(R_f h)\le2.35$, at $Y=0$. At fixed remote stretch, we evaluate this shear in both windows for the original fold and for each of the two relaxed folds.
\begin{center}\begin{tabular}{lrr}\toprule
 & Mouth window & Exterior window\\\midrule
Baseline & 0.34410 & 0.00227491\\
Mouth & 0.32825 & 0.00227491\\
Exterior & 0.34410 & 0.00224916\\
\bottomrule
\end{tabular}\end{center}
Relaxing the mouth modes reduces the RMS shear in the mouth window and leaves the exterior value unchanged to the precision shown. Relaxing the exterior modes changes the exterior shear slightly and leaves the sampled mouth shear unchanged.

\paragraph{The path in Letter Fig.~3.} We multiply both fitted mouth amplitudes above by a common $\kappa$. Equation (8) of the Letter instead varies the physical-space flow parameter $t$ of a single localized mode. In Fig.~3(a) we plot $10^3|\bm\chi_1-\bm\chi_0|/h$ at the baseline position $\bm\chi_0$ of each material point. For (b,c) we calculate 17 states on $-0.25\le\kappa\le1.75$. At $\kappa=1$, orders $(230,276)$ and $(310,372)$ give $10^5\delta U/(\mu h^2)=-8.4571,-8.4605$, respectively. At $\kappa=1.75$ orders $(160,192)$ and $(230,276)$ give $-3.6475,-3.6391$, both above the fitted energy. The surface RMS is $0.31706\mu$ there.

\clearpage
\section{Body dimensions and stress near the fold}
\label{sec:domainfields}
The reference body is the half-space $-\infty<X<\infty$, $Y\ge0$, in plane strain. The imposed remote stretches are $(\lambda,\lambda^{-1},1)$. The fold scale $h$ can be set from a measured current contact length $L=|y_T-y_C|$. For the original field at $\lambda_0=0.647$, $L/h=1.16635$. The surface labels $-\sqrt2 h\le X\le\sqrt2 h$ are brought into contact. The same reference semicircles at $R=\sqrt2$ and $R=\sqrt{2\tau}=25.5047$ separate the three energy regions, where $R=\sqrt{X^2+Y^2}/h$.

\begin{figure}[!htbp]\centering\includegraphics[width=\linewidth]{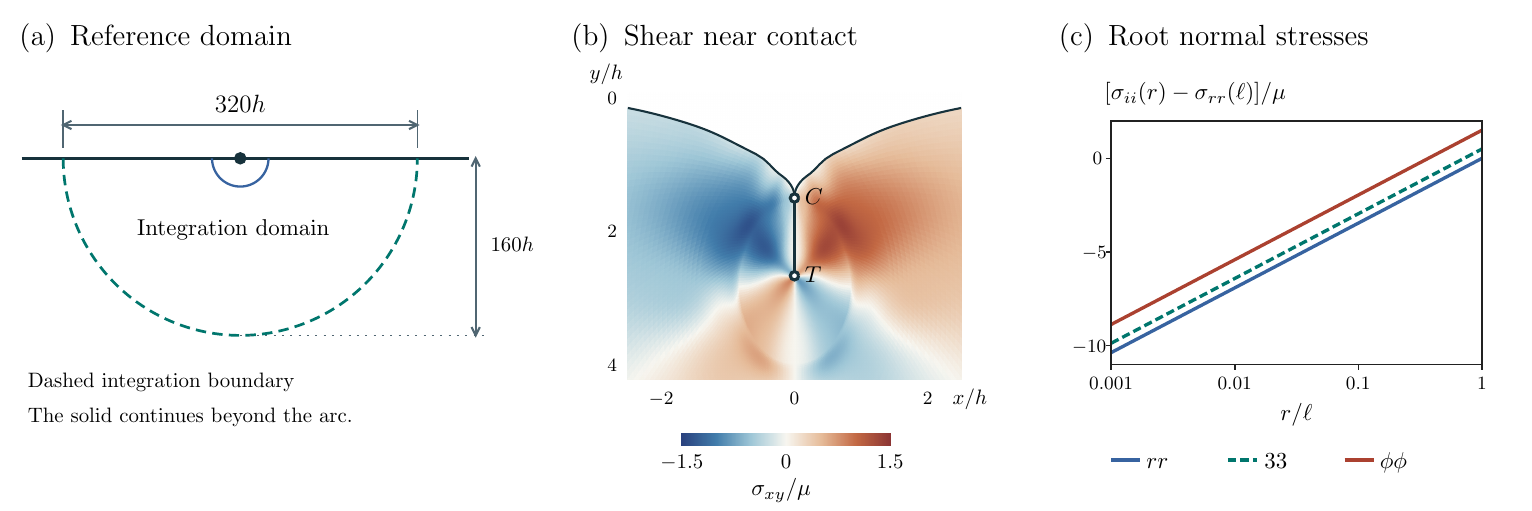}
\caption{Length scales and true stress at $\lambda_0$. (a) Section of the undeformed body. The solid blue arc marks the outer interface. (b) Cauchy shear $\sigma_{xy}/\mu$ on the deformed material, with the free boundary and contact segment $CT$ outlined. Depth $y$ increases downward. (c) Leading normal stresses of the locally equilibrated root, referred to the \emph{same} radial stress at a near-tip matching radius $\ell$. Each ordinate is $[\sigma_{ii}(r)-\sigma_{rr}(\ell)]/\mu$, with $i=r,3,\phi$.}\label{fig:blocktip}
\end{figure}

Figure~\ref{fig:blocktip}(a) shows the semicircle used for quadrature. Its diameter along the original surface is $320h$ and its maximum reference depth is $160h$. The displacement is specified by the same map beyond this arc and approaches uniform compression at infinity. No clamp, applied traction, or periodic boundary is placed on the arc. For the Gaussian trial field of Sec.~S1, the numerical tail estimate is below $1.4\times10^{-40}\mu h^2$ for the elastic energy beyond $R=160$ over $0.5\le\lambda\le1$. This estimate quantifies the truncation error for the half-space energy integral of the prescribed field. A finite specimen would require its own length, depth, and side and bottom boundary conditions.

Figure~\ref{fig:blocktip}(c) uses Eq.~\eqref{eq:tipstress}. Radial force balance gives $\partial_r\sigma_{rr}=(\sigma_{\phi\phi}-\sigma_{rr})/r=3\mu/(2r)$. The slopes with respect to $\ln(r/\ell)$ are the same for all three stresses. Their offsets from the radial curve are $0$, $\mu/2$ (axial), and $3\mu/2$ (hoop). All three become compressive on approach to $T$, whereas the limiting principal Green strains are $-1/4$, $1/2$, and $0$ in the radial, angular, and axial directions. The unknown common stress datum requires matching to an equilibrated surrounding field. The singular point itself is excluded. This root benchmark is at the construction stretch $\lambda_0$; the energy crossing of the frozen trial is evaluated at $\lambda_b$ in Sec.~S2.

\begin{figure}[!htbp]\centering\includegraphics[width=\linewidth]{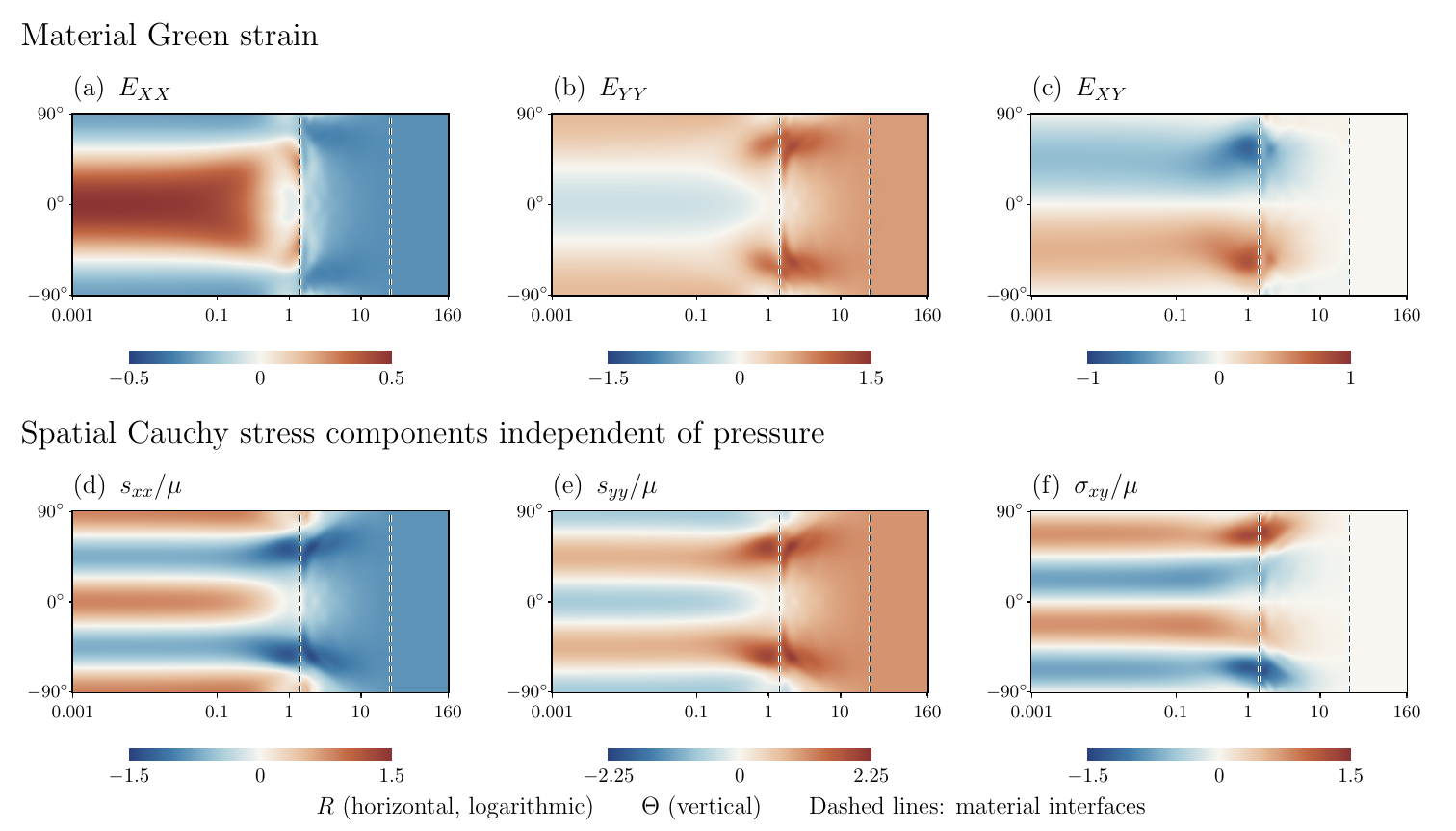}
\caption{Tensor components of the original fold at $\lambda_0$. The axes identify the \emph{same material points} in every panel: reference radius $10^{-3}\le R\le160$ and angle $-90^\circ\le\Theta\le90^\circ$ from the depth axis. Reading left to right crosses the core, transition, and exterior. The mouth labels are $(R,\Theta)=(\sqrt2,\pm90^\circ)$ and the tip lies at $R\to0$. The dashed lines mark the two joins; each panel has its own linear color scale. Uppercase indices refer to the reference axes and lowercase indices to the current axes. $E_{XY}$ is tensor shear.}\label{fig:atlas}
\end{figure}

\clearpage
\paragraph{Tensor components through all three regions.}
With the complete plane-strain gradient $\mathbf F_3=\mathrm{diag}(\mathbf F,1)$, set $\mathbf B_3=\mathbf F_3\mathbf F_3^T$. Alongside the material strain $\mathbf E_3$, the trial map gives every component of the deviatoric Cauchy stress $\mathbf s$:
\begin{align*}
 \mathbf E_3 &= (\mathbf F_3^T\mathbf F_3-\mathbf I_3)/2, \qquad
 \bm\sigma=\mu\mathbf B_3-p\mathbf I_3,\\
 \mathbf s &= \bm\sigma-\tfrac13\mathrm{tr}(\bm\sigma)\mathbf I_3
 =\mu\,[\mathbf B_3-\tfrac13\mathrm{tr}(\mathbf B_3)\mathbf I_3].
\end{align*}
Plane strain gives $E_{33}=E_{X3}=E_{Y3}=s_{x3}=s_{y3}=0$, $s_{33}=-(s_{xx}+s_{yy})$, and $\sigma_{xy}=s_{xy}$. Together with these plane-strain identities, the components in Fig.~\ref{fig:atlas} determine the full Green strain tensor and the deviatoric part of the Cauchy stress. The local pressure $p$ drops out of the shear and of every normal stress difference. To recover absolute normal stresses throughout the body one must also satisfy bulk force balance and surface and contact conditions; the nonzero free-surface shear in Sec.~S4 already tests one such condition. At infinity, the traction-free flat surface fixes $p_\infty=\mu\lambda_0^{-2}$ and $(\sigma_{xx},\sigma_{yy},\sigma_{33})/\mu=(\lambda_0^2-\lambda_0^{-2},0,1-\lambda_0^{-2})$.

The normal components are even under reflection and the shear components reverse sign. In the far field the two material normal strains approach $-0.29070$ and $0.69443$ and both shear components vanish.

\clearpage
\section{Energy bound when the contact labels can vary}
Write $\bm v_b$ for the original dimensionless map of the Letter before the imposed affine stretch. The two-mode variation in Fig.~3 fixes the contact endpoints. For a separate energy comparison we allow both the participating material labels and the current contact length to vary:

\[
 \bm v_*=\Phi_4\circ\cdots\circ\Phi_1\circ\bm v_b
       \circ\Psi_1\circ\cdots\circ\Psi_4,\qquad
 \bm\chi_*(\mathbf X)=h\F_\lambda\,\bm v_*(\mathbf X/h).
\]

All eight added maps approach the identity at infinity. The four reference maps $\Psi_j$ preserve $Y=0$ and act from right to left. The four spatial maps $\Phi_i$ act before the final affine stretch. We freeze all coefficients when varying $\lambda$. Each layer maps inputs $(u,Y)$ to outputs $(q,v)$ through a mixed-coordinate generating function,

\[
 S(q,Y)=qY+\sum_k d_k H_k(q)K_k(Y),\qquad u=S_Y,\quad v=S_q .
\]

Equality of the mixed derivatives gives each regular layer unit Jacobian. For a spatial layer, $H=q\exp[-(q/\ell_x)^2]$ and $K=\exp[-((Y-c)/\ell_y)^2]$. A reference layer uses the mean of $H(q-c)$ and $H(q+c)$ with $K=Y\exp[-(Y/\ell_y)^2]$ or $K=(Y^2/\ell_y)\exp[-(Y/\ell_y)^2]$. The first choice permits relabeling along the surface. The second fixes the surface pointwise and changes its normal derivative. The frozen field contains 140 additional spatial and 120 reference coefficients. Numerical checks of the mixed derivatives support invertibility. Admissibility of the underlying fold also relies on the geometric checks of Sec.~S1.

Evaluate the two dimensionless row integrals $A,B$ of Sec.~S2 on $D\bm v_*$. Since the imposed stretch multiplies its rows by $\lambda$ and $\lambda^{-1}$, the signed excess and the crossing are

\[
 e_\lambda=\tfrac12(\lambda^2 A+\lambda^{-2}B),\qquad
 \lambda_* =(-B/A)^{1/4},\qquad \varepsilon_*=1-\lambda_* .
\]

\begin{figure}[!htb]\centering\includegraphics[width=\linewidth]{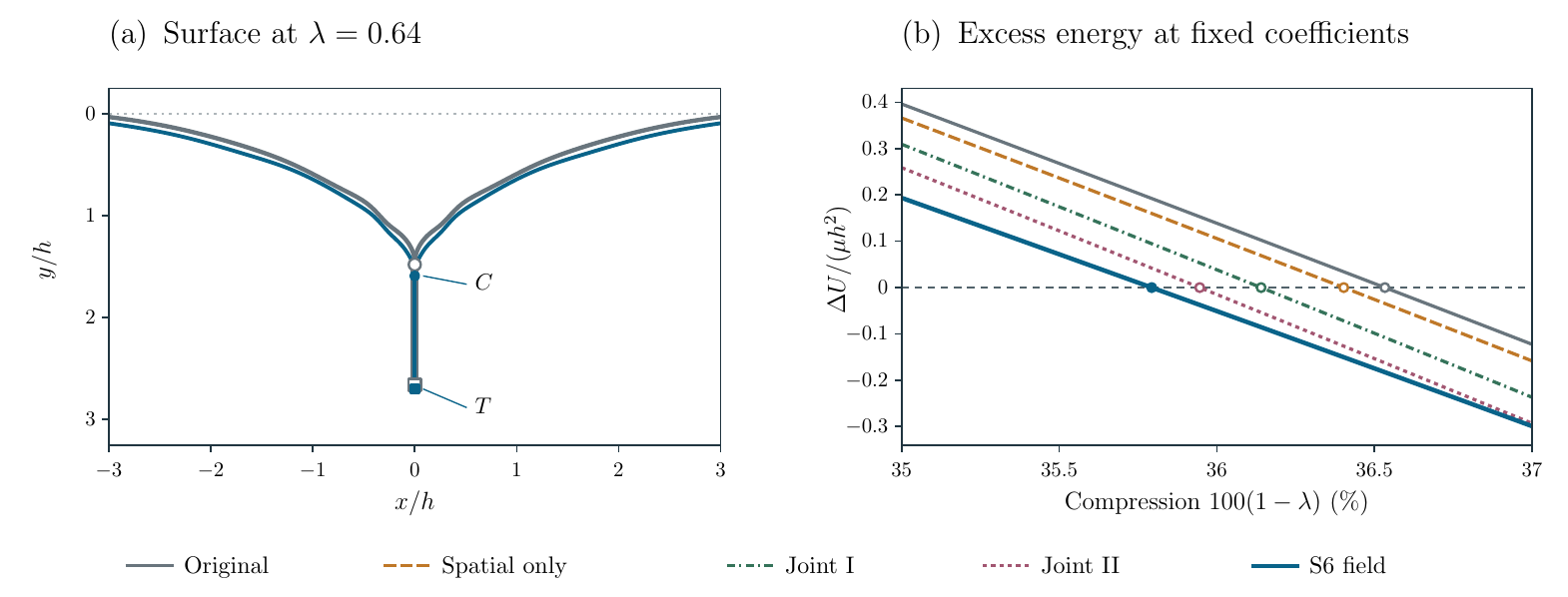}
\caption{Contact geometry and excess elastic energy. (a) Original (gray, open) and eight-layer (blue, filled) folds at $36\%$ compression, plotted to scale. Circles mark the mouth $C$ and squares the root $T$. (b) Each curve uses one fixed set of coefficients. The spatial-only trial varies the spatial map, while Joint I and II also vary the reference map. Points mark equal energy with the flat state. The blue curve uses the eight-layer field in (a) and Letter Fig.~4.}\label{fig:varyingcontact}
\end{figure}

For $A=19.1221821809$ and $B=-3.2498617494$, $e_\lambda$ increases with $\lambda$ and changes sign at $\lambda_*=0.64206923$. We checked the sign by direct integration in the original material coordinates. Both quadratures use orders $(144,176)$, with cutoff radii of $320h$ for the transformed integral and $240h$ for direct integration.
\begin{center}\small

\begin{tabular}{@{}lrr@{}}\toprule
 & Changed variables, $320h$ & Direct, $240h$\\ \midrule
$100(1-\lambda_*)$ & $35.793077$ & $35.793139$\\
$e_{0.637554}$ & $-0.1112693$ & $-0.1112536$\\
$e_{0.642}$ & $-0.0017001$ & $-0.0016848$\\
$e_{0.646}$ & $+0.0962302$ & $+0.0962453$\\ \bottomrule
\end{tabular}
\end{center}
Changing the cutoff of the transformed integral from $240h$ to $320h$ leaves the displayed crossing unchanged. The energy sign at $35.8\%$ compression agrees in both coordinates. Scaling $h$ then gives lower-energy folds arbitrarily close in displacement to the flat state. Taking the infimum over compressions admitting such folds yields the one-sided numerical bound $\varepsilon_{\rm loss}\lesssim35.7931\%$. At $\lambda=0.646$ the sampled contact shear reaches $0.1842\mu$ and the free-surface shear near the mouth has RMS $0.1619\mu$. These residuals preclude identifying the frozen field as an equilibrated crease.
\pagebreak
\paragraph{How the contact changes at the same load.}
Figure~\ref{fig:varyingcontact}(a) compares the original field and the eight-layer field at $\lambda=0.64$, with a common origin and fold scale $h$. We evaluate the composed map at $(X,0)$ and locate the mouth from $\Psi(X_C/h,0)=(\sqrt{2},0)$. The positive contact label moves from $X_C/h=1.4142$ to $1.2956$. The mouth deepens from $y_C/h=1.4788$ to $1.5903$ and the root from $y_T/h=2.6579$ to $2.6991$. Because the mouth moves farther, the contact length decreases from $1.1791h$ to $1.1087h$. At this load the original field costs $0.13875\,\mu h^2$ relative to the flat state, whereas the eight-layer field releases $0.05089\,\mu h^2$. The change in contact length is accompanied by a redistribution of strain in the bulk.

\paragraph{Reconstructing Fig.~4 and testing the bound.}
Write $\Psi=\Psi_1\circ\cdots\circ\Psi_4$, $\mathcal P=\Phi_4\circ\cdots\circ\Phi_1$, $Z=\Psi(\bm\xi)$ and $z=\bm v_b(Z)$. In original material coordinates the chain rule gives
\[
 M(\bm\xi)=D\mathcal P(z)\,D\bm v_b(Z)\,D\Psi(\bm\xi),\qquad
 A=\int (|M_{1\cdot}|^2-1)\dd^2\xi,\quad
 B=\int (|M_{2\cdot}|^2-1)\dd^2\xi .
\]
At each layer evaluate the implicit mixed-coordinate Jacobian of Sec.~S1 at that layer's input. Integrating instead over $Z$ leaves the area weight unchanged because $\det D\Psi=1$; the rightmost factor in $M$ must then be evaluated at $\Psi^{-1}(Z)$. The transformed and direct quadratures in the table therefore evaluate the same energy in $Z$ and $\bm\xi$, respectively. For Fig.~4 each curve uses one fixed pair $(A,B)$ at every load. Multiplying the energy by $2\lambda^2$ gives the sign test
\[
 2\lambda^2 e_\lambda=A(\lambda^4-\lambda_*^4),\qquad
 \partial_\lambda e_\lambda=A\lambda-B/\lambda^3>0
 \quad(A>0,\ B<0).
\]
The unique root gives equality. Both quadratures give strictly negative energy at $\lambda=0.642$. For any $\lambda<\lambda_*$ the energy difference scales as $h^2$ and the displacement perturbation as $h$ (Sec.~S2). Sending $h\to0$ gives a lower-energy competitor in every displacement neighborhood, hence the one-sided bound. For $\lambda>\lambda_*$ the positive sign applies only to this frozen shape.

\clearpage
\section{A finite crease with lower energy at 35.27\% compression}
\label{sec:tighter}
At $35.27\%$ compression, the field in Fig.~4 costs $0.12793\,\mu h^2$ relative to uniform compression. We now construct a finite crease that releases energy at the same load. As in Sec.~S6, both the material labels in contact and the current contact length can change. The fixed-endpoint variation in Fig.~3 is a separate calculation.

\paragraph{Additional changes in the reference and current configurations.}
Let $\bm v_*^{(a)}$ denote the eight-layer map $\bm v_*$ of Sec.~S6 with $\lambda_0=a$ in the core and the transition. We retain the contour parameters and Gaussian coefficients, set $a=0.650$, and hold it fixed as the imposed stretch $\lambda$ varies. We add four reference maps $R_i$ and five spatial maps $P_j$. With $\bm\xi=(X,Y)/h$, the deformation is given by

\begin{align}
 \bm v &= P_5\circ P_4\circ P_3\circ P_2\circ P_1
 \circ \bm v_*^{(0.650)}\circ R_1\circ R_2\circ R_3\circ R_4,\label{eq:field9}\\
 \bm\chi(h\bm\xi)&=h\,\mathrm{diag}(\lambda,\lambda^{-1})\,\bm v(\bm\xi).
\end{align}
The reference maps act first, starting with $R_4$. They redistribute material along the surface. The spatial maps move both members of each contact pair together. Each additional map takes $(u,z)$ to $(q,v)$ through a generating function
\begin{equation}
 S(q,z)=qz+\sum_{i,j} C_{ij}N_i(q)M_j(z),\qquad u=S_z,\quad v=S_q ,
 \label{eq:pot9}
\end{equation}
where $N_i$ and $M_j$ are B-splines of degree five. The spline term vanishes outside its support and is odd in $q$. For a reference map it vanishes on $z=0$, so this map preserves the material half-space.

\paragraph{Admissibility.}
A strictly positive $S_{qz}$ makes each scalar inversion unique, and equality of the mixed derivatives gives unit Jacobian. The B-spline coefficients of the mixed derivative give $S_{qz}>0.7123$ for each of the nine maps. The corresponding bound for the Gaussian maps is $0.1001$.

For the modified contours, the interval calculations give
\[
 D>0.2503,\qquad
 \zeta_1/\sin\theta>1.4769,\qquad
 (I_J-1/2)/s^{3/2}>0.00642
\]
in the transition, with ratios interpreted by limits at the endpoints. In particular, at fixed depth $\zeta_2=c+b\cos\theta$ one has
$\partial_J\zeta_1|_{\zeta_2}=D/(b\sin\theta)>0$ on $0<\theta<\pi$. The axial endpoints move apart as $J$ increases, so the contours are nested. Since $H(J,\pi)=\pi I_J>\pi/2$, the free faces separate outside the core. The additional maps preserve surface contact without introducing bulk overlap.

\paragraph{Contact geometry at the same stretch.}
At $\lambda=0.6473$, the two fields have the following contact geometries and normalized excess energies. The scale $h$ is the same in both rows.
\begin{center}\small
\begin{tabular}{@{}lrrrrr@{}}
\toprule
Field & $X_C/h$ & $y_C/h$ & $y_T/h$ & $L/h$ & $e_{0.6473}$\\
\midrule
Sec.~S6 & 1.2956 & 1.5724 & 2.6686 & 1.0962 & $+0.127930$\\
Eq.~\eqref{eq:field9} & 1.2586 & 1.8767 & 2.9561 & 1.0794 & $-0.000347$\\
\bottomrule
\end{tabular}
\end{center}
The mouth moves deeper by $0.3043h$ and the root by $0.2875h$. Thus the contact shortens by only $0.0168h$ as the energy difference changes sign.

\clearpage
\paragraph{Energy comparison at fixed shape.}
For the field in Eq.~\eqref{eq:field9}, write $K=D_{\bm\xi}\bm v-\mathbf I$. The identity $\det(\mathbf I+K)=1$ gives $K_{22}=-K_{11}-\det K$. The horizontal displacement decays at both ends of each line parallel to the surface. Hence $\int K_{11}\,\dd^2\xi=0$ over the half-space. Eliminating this integral from the row energies in Sec.~S6 reduces cancellation in the far field and gives
\begin{align}
 A&=\int_{\xi_2>0}|K_{1\cdot}|^2\,\dd^2\xi,\qquad
 B=\int_{\xi_2>0}(|K_{2\cdot}|^2-2\det K)\,\dd^2\xi,\\
 e_\lambda&=\frac{U_{\rm fold}-U_{\rm flat}}{\mu h^2}
 =\tfrac12(\lambda^2 A+\lambda^{-2}B),\qquad
 \lambda_* =(-B/A)^{1/4} .\label{eq:zero9}
\end{align}
Here $A>0>B$, so the energy decreases as the compression increases. A larger ratio $-B/A$ moves the equal-energy point to a smaller compression.

\paragraph{Two evaluations of the energy.}
We first reconstruct material and deformed positions on Gauss--Legendre panels and differentiate the interpolated positions. With 805,376 interior points we obtain $A=19.31687852$ and $B=-3.39153727$. The estimated equal-energy compression is $35.26861\%$. Replacing the area integral of $\det K$ by its boundary integral gives the same value to the displayed precision.

A separate calculation uses the chain rule for the deformation gradient and fourth-order Taylor models with remainder bounds. We integrate over 1,151,833 cells in the core, transition, and exterior and bound the remaining contribution beyond $R=1000$ in the coordinates of the seed. We use binary64 arithmetic with rounding to nearest. Including allowances for rounding, implicit inversion, and spline knot crossings gives
\[
 A\in[19.3168280,19.3169290],\qquad
 B\in[-3.3916297,-3.3914451].
\]
Using the unrounded bounds on $A$ and $B$ in Eq.~\eqref{eq:zero9}, we obtain the following intervals, rounded outward.
\begin{center}
\small
\begin{tabular}{@{}rrcr@{}}
\toprule
Compression & $\lambda$ & Interval for $e_\lambda$ & Sign\\
\midrule
$35.000\%$ & 0.65000 & $[+0.066916,\,+0.067157]$ & positive\\
$35.268\%$ & 0.64732 & $[+0.000032,\,+0.000274]$ & positive\\
$35.269\%$ & 0.64731 & $[-0.000218,\,+0.000024]$ & unresolved\\
$\mathbf{35.270\%}$ & 0.64730 & $[-0.000468,\,-0.000226]$ & \textbf{negative}\\
\bottomrule
\end{tabular}
\end{center}
Equation~\eqref{eq:zero9} places the equal-energy compression of this field in $[35.26812\%,35.26910\%]$. These numerical bounds apply only to this trial field and depend on the implementation and floating-point assumptions.

\paragraph{Implication for stability.}
At $35.27\%$ compression the energy remains lower as $h$ decreases, while the displacement perturbation tends to zero. This gives a one-sided numerical upper bound on the compression for loss of strong local minimality in the class allowing surface self-contact. The positive sign at $35\%$ concerns only this shape. Neither the equilibrium load nor the optimality of the field follows from this comparison.

At the precision reported by Hohlfeld and Mahadevan [Ref.~9 of the Letter], the equal-energy compression of this field rounds to their value of $35.3\%$ for sulcification. In related work, Lonati and Riccobelli (\href{https://arxiv.org/abs/2612.24194v1}{arXiv:2612.24194}, 2026) used smooth, injective approximations of nearly closed folds to test quasiconvexity at the boundary.